\documentclass[10pt,twocolumn,amsmath,amssymb,aps,prl,longbibliography,
               floatfix,footinbib]{revtex4-2}
\usepackage{graphicx,bm,mathtools,mathrsfs}
\usepackage{dcolumn,amstext,color}
\usepackage{tikz}
\usetikzlibrary{arrows.meta,calc,positioning,shapes,
                decorations.markings,decorations.pathmorphing}
\definecolor{linkblue}{RGB}{22,67,123}
\usepackage[colorlinks=true,linkcolor=linkblue,citecolor=linkblue,
            urlcolor=linkblue]{hyperref}
\usepackage{orcidlink}

\hypersetup{pdfauthor={Yun Fang, Xingyu Lu, Huan Xu, Yuchen Yang, Yong Zhang},pdfsubject={Local conservative two-body dynamics at 6PN},pdftitle={Local Conservative Dynamics of Binary Systems at Sixth Post-Newtonian Order}}
\newcommand{\prlsec}[1]{\par\addvspace{.65\baselineskip}\noindent
  \textbf{#1.}---\ignorespaces}
\newcommand{\prlsubsec}[1]{\par\addvspace{.35\baselineskip}\noindent
  \textit{#1.}---\ignorespaces}

\usepackage{booktabs}
\newcommand{\LL}{\mathcal L}
\newcommand{\M}{\mathsf M}
\newcommand{\Z}{Z_{\rm path}}
\newcommand{\FP}{\operatorname{FP}}
\newcommand{\loc}{\mathrm{loc}}
\newcommand{\dd}{\mathrm d}

\newcommand{\Bf}{\mathrm{B}}

\newcommand{\Li}{\operatorname{Li}}
\newcommand{\spaceset}{\setlength{\abovedisplayskip}{6pt plus 2pt minus 2pt}\setlength{\belowdisplayskip}{6pt plus 2pt minus 2pt}\setlength{\abovedisplayshortskip}{2pt}\setlength{\belowdisplayshortskip}{4pt}}

\newcommand{\EE}{\mathcal E}
\newcommand{\ke}{\kappa}
\newcommand{\HH}{\mathcal H}

\usepackage{microtype}
\begin{document}
\righthyphenmin=3
\hyphenation{selects}

\author{Yun Fang\textsuperscript{a,b}
\!\orcidlink{0000-0003-0065-8622}}
\email{fangyun@nbu.edu.cn}

\author{Xingyu Lu\textsuperscript{c}}
\author{Huan Xu\textsuperscript{c}}
\author{Yuchen Yang\textsuperscript{a,b,c}
\!\orcidlink{0009-0009-4094-4595}}
\email{2511690096@nbu.edu.cn}

\author{Yong Zhang\textsuperscript{a,b}
\!\orcidlink{0000-0002-3522-0885}}
\email{zhangyong1@nbu.edu.cn}

\affiliation{
\textsuperscript{a}Institute of Fundamental Physics and Quantum Technology
\& School of Physical Science and Technology,
Ningbo University, Ningbo, Zhejiang 315211, China
\\
\textsuperscript{b}Zhejiang Key Laboratory of Extreme Universe,
Ningbo University, Ningbo, Zhejiang 315211, China
\\
\textsuperscript{c}Ant Group, Hangzhou, Zhejiang 310023, China
}

\title{Local Conservative Dynamics of Binary Systems at Sixth Post-Newtonian Order}
\begin{abstract}
We derive the local conservative Hamiltonian at sixth post-Newtonian order for two nonspinning point masses on general orbits and at arbitrary mass ratio. At this order the binding energy and periastron advance depend on interactions at sixth and seventh order in Newton's constant $G$, beyond the reach of a fifth-order scattering calculation. With a common prescription for subtracting the gravitational tail, scattering and bound motion agree on the $G^5$ term quadratic in the symmetric mass ratio. The eccentricity dependence of the radial action separates the $G^6$ interaction from the $G^7$ potential. The same velocity-dependent coefficient can be isolated near a circular orbit by combining the binding energy and periastron advance. Both local quantities contain a two-centre integral that we evaluate in terms of Dirichlet beta values.
\end{abstract}
\maketitle
\spaceset

\prlsec{Introduction}
How much can the deflection of two masses in a close encounter tell us about their motion in a bound orbit? The deflection angle and the advance of the periastron both probe the radial momentum~\cite{Damour:1999cr,Bini:2017wfr,Kalin:2019rwq,Kalin:2019inp}, but the two problems organize the weak-field expansion differently. At fixed incoming velocity the post-Minkowskian (PM) expansion resolves successive powers of Newton's constant $G$~\cite{Westpfahl:1985tsl,Ledvinka:2008tk,Damour:2016gwp,Bern:2019nnu,Bern:2021yeh,Dlapa:2021vgp}. For a bound orbit, the post-Newtonian (PN) expansion counts $v^2$ and $GM/r$ at the same order~\cite{Einstein:1938yz,deAndrade:2000gf,Blanchet:2013haa,Schafer:2018jfw}, where $M$ is the total mass and $r$ the separation. At sixth post-Newtonian (6PN) order, $(GM/r)^5v^4$, $(GM/r)^6v^2$ and $(GM/r)^7$ thus enter together. Even a full \mbox{5PM} scattering calculation leaves the last two interactions undetermined.

The connection between scattering and bound motion becomes more subtle at \mbox{4PN}, when gravitational waves scattered by the binary's own field couple the motion at different times~\cite{Damour:2014jta,Galley:2015kus,Foffa:2011np,Foffa:2019eeb,Almeida:2021xwn}. Separating this tail from the scattering angle has yielded local Hamiltonians at \mbox{4PM} for general masses~\cite{Dlapa:2024cje,Bini:2024tft} and at \mbox{5PM} through first self-force order~\cite{Driesse:2024xad,Dlapa:2025biy}. At \mbox{6PN}, Bini, Damour and Geralico combined scattering, self-force and bound-orbit data to fix the local dynamics up to four coefficients in their prescription~\cite{Bini:2019nra,Bini:2020wpo,Bini:2020nsb}. The six-loop potential for fixed sources~\cite{Brunello:2025gpf,Liu:2026sib} supplies only part of the reduced $G^7$ interaction, since eliminating accelerations and transforming to the centre of mass also contribute.

In this Letter we derive the local \mbox{6PN} Hamiltonian for arbitrary mass ratios using a common tail subtraction for scattering and bound motion. At $G^5$ both calculations give the same coefficient quadratic in the symmetric mass ratio. At $G^6$ a single eccentricity coefficient of the radial action isolates the velocity-dependent interaction. Circular solutions at two mass ratios then determine the two remaining coefficients at $G^7$.
We will present the field-theory derivation in detail in a companion paper~\cite{Fang:6PNcompanion}.
\prlsec{Local Hamiltonian}
We set $c=1$ and write $M=m_1+m_2$, $\mu=m_1m_2/M$ and $\nu=\mu/M$. In the centre-of-mass frame we use the relative canonical variables $\mathbf r,\mathbf p$ and define
\begin{equation}
 u=\frac{GM}{r},\quad Y=\frac{\mathbf p^2}{\mu^2},\quad
 w=\dot{\mathbf r}^{\,2},\quad L_r=\ln(r/s).
\end{equation}
Here $s$ is a constant matching length, and the time coordinate agrees with inertial time at infinity. In isotropic coordinates the Hamiltonian depends on the momentum through $Y$ alone. For $\HH=(H^{\loc}_{\M}-M)/\mu$ our result is
\begin{align}\label{ham}
 \HH_{6\mathrm{PN}}&=\sum_{i=0}^7 u^iY^{7-i} h_i(\nu,L_r),\notag\\
 h_i&=a_i+\pi^2 b_i+g_i L_r-D_i .
\end{align}
Table~\ref{tab:ham} gives $a_i,b_i,g_i$. The remainder $D_i$ is nonzero only at $i=6,7$ and is given in Sec.~S1 of the Supplemental Material (SM). This convention retains the logarithms in the local Hamiltonian. We omit spin, absorption and finite-size interactions.

\begin{table*}[t]
\centering
\caption{The local \mbox{6PN} Hamiltonian in isotropic coordinates. The rows multiply $u^iY^{7-i}$ in Eq.~\eqref{ham}. Each column gives a power of the symmetric mass ratio. The three blocks give the rational part, the coefficient of $\pi^2$ without $\ln 2$, and the coefficient of $L_r$. Subtract $D_i$ of Sec.~S1 for the remaining terms at $i=6,7$. Dashes and omitted entries denote zero.}\label{tab:ham}
\begingroup\footnotesize\setlength{\tabcolsep}{2pt}\renewcommand{\arraystretch}{1.12}
\begin{tabular*}{.995\textwidth}{@{\extracolsep{\fill}}lrrrrrrr@{}}
\toprule
 & $1$ & $\nu$ & $\nu^2$ & $\nu^3$ & $\nu^4$ & $\nu^5$ & $\nu^6$\\
\midrule
$a_0$ & $33/2048$ & $-429/2048$ & $2145/2048$ & $-1287/512$ & $3003/1024$ & $-3003/2048$ & $429/2048$\\
$a_1$ & $273/1024$ & $-819/256$ & $1785/128$ & $-105/4$ & $75/4$ & $-3/2$ & $-1$\\
$a_2$ & $441/256$ & $-9849/512$ & $36129/512$ & $-10821/128$ & $-2505/256$ & $17175/512$ & $693/512$\\
$a_3$ & $2805/512$ & $-1947527/32256$ & $3093791/17920$ & $5787/320$ & $-168131/512$ & $-19425/256$ & \textendash\\
$a_4$ & $2275/256$ & $-561999979/4233600$ & $106897171/604800$ & $682162867/604800$ & $146987/192$ & $1855/32$ & $-105/128$\\
$a_5$ & $891/128$ & $-10061374901/16464000$ & $-660696733/336000$ & $-11807321/4200$ & $-458303/768$ & $-1035/128$ & \textendash\\
$a_6$ & $21/8$ & $-21505594181/13891500$ & $-6556399784609/6193152000$ & $43516873/9450$ & $5023/32$ & $-143/32$ & $7/32$\\
$a_7$ & $-1/64$ & $66707969563/31752000$ & $8968409272373/2064384000$ & $-54050939/37800$ & $-3689/96$ & $7/16$ & \textendash\\
\midrule
$b_4$ & \textendash & $-2337139/25165824$ & $-104939/16384$ & $-25729/4096$ & $-41/64$ & \textendash & \textendash\\
$b_5$ & \textendash & $23929401387/293601280$ & $191617687/1146880$ & $79336867/491520$ & $2501/1024$ & \textendash & \textendash\\
$b_6$ & \textendash & $15425463449/165150720$ & $-89277291863/660602880$ & $-14086927/30720$ & $-369/128$ & \textendash & \textendash\\
$b_7$ & \textendash & $-5018970821/28311552$ & $-116307129811/283115520$ & $6875129/61440$ & $287/128$ & \textendash & \textendash\\
\midrule
$g_4$ & \textendash & $5827/504$ & $-197/70$ & $148/5$ & \textendash & \textendash & \textendash\\
$g_5$ & \textendash & $-3191999/29400$ & $-52853/140$ & $-1377/10$ & \textendash & \textendash & \textendash\\
$g_6$ & \textendash & $4816526/6615$ & $1659449/1575$ & $2888/15$ & \textendash & \textendash & \textendash\\
$g_7$ & \textendash & $2133917/14175$ & $383408/1575$ & $596/15$ & \textendash & \textendash & \textendash\\
\bottomrule
\end{tabular*}\endgroup
\end{table*}

For matching to the field calculation it is convenient to use $\LL=(L^{\loc}_{\M}+M)/\mu$. Its leading term is $u+w/2$, and we write
\begin{equation}\label{main}
 \LL_{6\mathrm{PN}}=\sum_{i=0}^7 u^iw^{7-i}
 \big[P_i(\nu)+Q_i(\nu)L_r\big].
\end{equation}
The velocity is $\dot{\mathbf r}=\partial H^{\loc}_{\M}/\partial\mathbf p$. Thus $Y=w(2\LL_w)^2$ and $\HH=2w\LL_w-\LL$, where the derivative is taken at fixed $r$. For $n\geq1$, series inversion gives the useful formula
\begin{equation}\label{inverse}
 [Y^n]\HH=\frac{[w^{n-1}](2\LL_w)^{1-2n}}{2n(2n-1)} .
\end{equation}
Indeed $\partial\HH/\partial\sqrt Y=\sqrt w$ and $\sqrt Y=2\sqrt w\,\LL_w$. We apply Eq.~\eqref{inverse} to the action through \mbox{6PN}, including all lower orders. At $Y=0$ one has $\HH(u,0)=-\LL(u,0)$. This explains why the entire $u^7$ term simply changes sign, whereas the $u^6Y$ term contains products of lower-order interactions.

\prlsec{Potential and radiation terms}
We use the worldline effective field theory of gravitating bodies~\cite{Goldberger:2004jt,Levi:2018nxp,Kalin:2020mvi,Mogull:2020sak}. We work in harmonic gauge at fixed worldlines $y_A^\alpha(t)$ and continue the number of spatial dimensions to $d=3+\epsilon$~\cite{Goldberger:2004jt,Damour:2001bu,Blanchet:2003gy,Jaranowski:2013lca,Foffa:2019yfl}. To organize the nonlinear couplings, rescale both masses by $\alpha$. On shell, the derivative of the field-eliminated action $S_\star$ with respect to $\alpha$ acts only on the explicit worldline sources, since the metric satisfies the field equations. With $z_A=\sqrt{-g_{\rho\sigma}(y_A)\dot y_A^\rho\dot y_A^\sigma}$ and $\dot y_A^0=1$, we have
\begin{equation}
 [\alpha^{i+1}]S_\star=-\frac{1}{i+1}\int\dd t\,
 [\alpha^i]\sum_A m_A z_A(\alpha).
\end{equation}
This identity generates the action at a given mass degree from the metric one degree lower. The worldlines are then varied subject to the orbital boundary conditions. In particular we retain the variation of the common position of the two bodies.

Extracting a potential from scattering amplitudes~\cite{Bjerrum-Bohr:2018xdl,Cheung:2018wkq,Kosower:2018adc,Bern:2019crd} requires care in the presence of radiation. At \mbox{4PM}, for instance, the impulse contains both potential~\cite{Bern:2021dqo,Dlapa:2021npj} and radiative contributions~\cite{Kalin:2022hph,Jakobsen:2022psy,Dlapa:2022lmu,DiVecchia:2022piu}. Tail terms complicate the continuation to bound motion~\cite{Damour:2016abl,Cho:2021arx,Blanchet:2017rcn}. We define the local radial characteristic in a fixed monopole prescription $\M$ by
\begin{equation}\label{split}
 I^{\loc}_{\M}=\FP_{\epsilon=0}
 \big(I_p+\operatorname{Re}\mathcal B_E-I_{\rm Pf}\big).
\end{equation}
The potential contribution $I_p$ includes the response of both worldlines. The first Born term $\mathcal B_E$ describes virtual radiation propagating in the field of the conserved energy monopole $E$. In $\mathcal B_E$ we subtract the common potential expansion once~\cite{Beneke:1997zp,Manohar:2006nz,Porto:2017dgs,Bernard:2017bvn,Foffa:2019yfl}. The reference tail $I_{\rm Pf}$ is evaluated on the perturbed lower-order orbit with Fourier multiplier $-2[\gamma_{\rm E}+\ln(2s|\omega|)]$ at nonzero frequency (Sec.~S2). The finite part in Eq.~\eqref{split} is taken after combining the Laurent series.

The dimensional regularization scale $\ell$ cancels between regions~\cite{Galley:2015kus,Foffa:2019yfl,Blanchet:2019rjs}. By contrast, changing the matching length $s$ moves terms between the local action and its complement, including terms induced by lower-order iterations. The complement contains the subtracted tail and may also contain equal-time terms. Memory and angular-momentum tails~\cite{Almeida:2023yia,Henry:2023sdy,Porto:2024cwd,Almeida:2024lbv,Almeida:2026clf} are distinct from the energy-monopole term $\mathcal B_E$. We use the same $s$ for scattering and bound motion.

\prlsec{Radial action and mass dependence}
Let $h=E/M=\sqrt{1+2\nu(\gamma-1)}$, where $\gamma$ is the relative Lorentz factor at infinity for scattering. For bound motion we continue $\gamma$ using this energy relation. Set $y=\gamma^2-1$. For scattering at angular momentum $J$, the impact parameter is $b=Jh/(\mu\sqrt y)$. At PM order $i\ge2$ introduce
\begin{align}
 \beta_i&=\Bf\big((i-1)/2,1/2\big),\notag\\
 L_i&=\ln(b/s)+\tfrac12\big[\psi(i/2)-\psi((i-1)/2)\big].
\end{align}
The Euler beta function comes from integrating $r^{-i}$ on a straight trajectory. Its logarithmic derivative gives the shift of the logarithm, with $\psi$ the digamma function. We define
\begin{equation}\label{norm}
 \mathcal K_{im}(L_i)=
 [\nu^m (GM/b)^i y^{7-i}(\ln y)^0]\,
 \frac{\sqrt y\,I_{\M}^{\loc}}{\mu b\,\beta_i}.
\end{equation}
The characteristic includes both legs of the orbit, with the free and long-range primitives removed at fixed charges. Differentiating with respect to $J$ gives the local deflection angle~\cite{Kalin:2019inp,Bern:2021yeh,Bjerrum-Bohr:2021wwt}. In particular, a term in Eq.~\eqref{norm} contributes
\begin{align}\label{angle}
 \chi^{\loc}_{im}={}&\frac{\beta_i h}{y}\left(\frac{GM}{b}\right)^i
 y^{7-i}\nu^m\notag\\
 &\times\big(i-1-\partial_{L_i}\big)\mathcal K_{im}(L_i)
\end{align}
to $-\partial_J I_{\M}^{\loc}$ at fixed $E$. The derivative of $L_i$ mixes the logarithmic coefficient into the finite deflection.

At fixed incoming velocities and $b$, the potential impulse at order $G^i$ divided by $m_1m_2$ is a symmetric mass polynomial of degree $i-1$~\cite{Damour:2019lcq}. Writing its monomials in terms of $M$ and $m_1m_2$ bounds the degree in $\nu$ of the normalized potential integral by $\lfloor(i-1)/2\rfloor$. Radiation terms must be treated separately. This bound holds before the conversion to Eq.~\eqref{main}. Lower-order iterations can produce higher powers of $\nu$ in individual velocity coefficients.

We use the free dispersion relation and the energy shell through \mbox{3PM}. At fixed $y$ and $GM/b$ we use the probe and linear-in-$\nu$ terms of the normalized characteristic at higher PM orders. The overlap with scattering and self-force results provides checks~\cite{Bern:2019nnu,Kalin:2020fhe,Dlapa:2024cje,Dlapa:2025biy,Bini:2020nsb,Driesse:2024xad,Blumlein:2020znm,Blumlein:2021txj}. Once the logarithms and the radiation contributions above the mass bound are included, the bound leaves one quadratic mass coefficient at each of \mbox{5PM} and \mbox{6PM}, and a quadratic and a cubic one at \mbox{7PM}. We denote their finite parts by
\begin{align}
 K_5&=\mathcal K_{52}(0),& K_6&=\mathcal K_{62}(0),\notag\\
 A_{72}&=\mathcal K_{72}(0),&A_{73}&=\mathcal K_{73}(0).
\end{align}
An insertion $u^iw^{7-i}$ first contributes at order $G^i$. The transformation between the radial coefficients and the velocity polynomials is consequently triangular. Its diagonal is unity with the normalization of Eq.~\eqref{norm} (Sec.~S2).

\prlsubsec{Scattering at order $G^5$}
To compare with the scattering angle we first isolate the quadratic mass term. At $G^5$ the six powers of the source masses are distributed between the worldlines as $5+1$, $4+2$ or $3+3$. After division by $m_1m_2 M^4$ and addition of the exchanged terms, the three mass factors are $1-4\nu+2\nu^2$, $\nu(1-2\nu)$ and $\nu^2$. The quadratic part is therefore obtained with weights $(2,-2,1)$, counting the equal partition once.

In $d$ spatial dimensions the potential characteristic scales as $b^{-4-5\epsilon}$. Converting the deflection angle to Eq.~\eqref{norm} requires dividing by $(4+5\epsilon)\beta_5$ before taking the finite part. The potential and subtracted wave residues are $434/75$ and $-434/75$. Expanding the divisor against the potential pole contributes $-217/30$ to the finite part. Adding the two regions gives
\begin{align}\label{five}
 \mathcal K_{52}(L_5)&=K_5-\frac{868}{75}L_5,\notag\\
 K_5&=\frac{1912766797}{1612800}-\frac{6230951}{53760}\pi^2 .
\end{align}
For comparison we use the potential plus conservative single-tail half-angle in Eq.~(VI.22) of Ref.~\cite{Brunello:2026mkv}, with the time subtraction in Sec.~S2~\cite{Dlapa:2026oyq}. The coefficient of $L_5$ from the previously determined interactions is $1427/100$. Its subtraction gives $[\nu^2]Q_5=-868/75-1427/100=-7753/300$. Both the logarithmic and finite terms agree with the scattering calculation.

\prlsubsec{From scattering to bound motion}
For bound motion we use the radial action $J_r=(2\pi)^{-1}\oint p_r\,\dd r$ at fixed $E,J$. Set $\tau=(GM\mu/(hJ))^2$, $D=1+y/\tau$ and $U=u/\tau$. To Newtonian accuracy $D$ is the squared eccentricity, $U=1+\sqrt D\cos\chi$ and $w/\tau=D-1+2U$, with $\chi$ the true anomaly. The variation of $J_r$ is the time integral of the perturbing Lagrangian over a radial period divided by $2\pi$. For a new \mbox{6PN} term the Newtonian orbit suffices, so a unit insertion of $u^iw^{7-i}$ contributes $\tau^6 R_i(D)$ to $J_r/J$, where
\begin{equation}\label{responses}
 R_i=\frac{1}{2\pi}\int_0^{2\pi}\!\dd\chi\,
 U^{i-2}(D-1+2U)^{7-i}.
\end{equation}
We subtract the known terms through $G^4$, lower-order iterations and logarithms. The combination $(-5,4,-8,64)/105$ of the first four coefficients in $D$ selects $R_5$ and annihilates $R_6$ and $R_7$. The potential and wave residues $\pm1154/75$ cancel. After subtracting the projection at $K_5=0$, the finite difference reproduces Eq.~\eqref{five} (Sec.~S2).

The distinction between the two higher orders is particularly simple. Equation~\eqref{responses} gives
\begin{align}
 R_6&=1+8D+\tfrac{51}{8}D^2+\tfrac38D^3,\notag\\
 R_7&=1+5D+\tfrac{15}{8}D^2 .
\end{align}
On a Newtonian circle $w=u$, so the action probes only the sum of the two coefficients. Radial motion separates them~\cite{Bini:2020nsb,Barausse:2011dq}. With $K_5$ fixed, the $D^3$ moment isolates $K_6$ because $[D^3]R_7=0$. At $\nu=2/9$ its response to $K_6$ is $(2/9)^2(3/8)=1/54$.

The field calculation distinguishes the two PM orders before the orbital integration. At $G^5$ we include terms quartic in velocity and vary the lower-order trajectories. At $G^6$ a velocity pair suffices. For example, consider the transverse and radial coefficients $T$ and $R$ of such a pair. With $p=d-2$ and $B=U\exp[\epsilon\ln(\ell\tau U/GM)]$, the Newtonian equations in $d$ dimensions give
\begin{equation}
 \label{radialidentity}\frac{\dd}{\dd t}(r B^6\dot r)=
 B^6\big(w-6p\dot r^2-p\tau B\big).
\end{equation}
Averaging the total derivative reduces the coefficient of $B^6w$ to $T+(R-T)/(6p)$ and shifts the coefficient of $B^7$. The $B^7$ term drops out of the continued cubic projection. The factor $1/p$ must be retained in products with poles.

The orbital average must likewise be continued in $d$. In the cubic projection this amounts to subtracting the continued static response times the constant moment (Sec.~S2). The potential and wave poles are now $\mp60029/13608$, respectively. The field result and the prediction at $K_6=0$ have the same slope $60029/6804$ in $\ln[GM/(\tau s)]$. Multiplying their finite difference by 54 gives $K_6$.

For a second projection we extract the $\nu^2$ term and use the lower moments. At $\ell\tau=GM$ the projector
\begin{align}
 W_*={}&5[D^0]-[D^1]\notag\\
 &+\left(\frac{14784}{13}-\frac{1655792}{845}\epsilon\right)[D^4]
\end{align}
removes the static term through $O(\epsilon^2)$. The fourth moment accounts for double poles in individual contributions. The simple poles are $\mp421387/105$ and the response to $K_6$ is $-3$. A third projection uses the $D^2$ moment (Sec.~S2). All three give $K_6=478.4451510739\ldots$ with vanishing analytic differences. They share spatial integrals and lower-order fields (Sec.~S3). Projecting the Cartesian tensors directly reproduces all 16 groups of integrands before orbital averaging.

\prlsubsec{Mass dependence at order $G^7$}
It remains to determine the $\nu^2$ and $\nu^3$ terms at $G^7$. For this purpose we evaluate the stationary action at fixed angular frequency $\Omega$. A change of radial coordinate leaves the stationary value unchanged. This permits a direct comparison between the field calculation in harmonic gauge and Eq.~\eqref{main} in isotropic coordinates.

Let $X=m_1/M$, $\nu=X(1-X)$ and $x=(GM\Omega)^{2/3}$. Introduce the Newtonian radius in $d$ dimensions by $R_d^{p+2}=pGM\ell^\epsilon/\Omega^2$. For relative separation $R=aR_d$ and common displacement $b_c R$ along the line of centres, the leading reduced Lagrangian in units of $\Omega^2 R_d^2$ is
\begin{equation}
 \LL_0=\frac{a^2}{2}(1+b_c^2/\nu)+\frac{a^{-p}}p .
\end{equation}
Its Hessian at $(a,b_c)=(1,0)$ is $\operatorname{diag}(p+2,1/\nu)$. Once the stationary equations have been solved through second order, the residual third-order gradients $g_a,g_b$ contribute
\begin{equation}
 -\frac{g_a^2}{2(p+2)}-\frac{\nu g_b^2}{2}
\end{equation}
at sixth order. The second term arises from the displacement of the common centre even at zero total momentum. We retain the dimension dependence of the gradients until the poles cancel.

Denote by $F_X$ the coefficient of $x^7$ from the stationary field calculation. Let $O_X$ be the result from the local action with $A_{72}=A_{73}=0$, retaining both moving terms and all iterations. Their difference obeys
\begin{equation}\label{stations}
 Y_X=\frac{F_X-O_X}{\nu^2}=A_{72}+\nu A_{73}.
\end{equation}
The field calculation gives $Y_{1/3}=4305.556837242\ldots$ and $Y_{1/4}=4306.360132992\ldots$. We use both values to fix $A_{72}$ and $A_{73}$ (Sec.~S1). The resulting prediction $Y_{1/5}=4306.996343226\ldots$ awaits an independent field calculation.

\prlsec{Analytic result}
We now invert the radial action at fixed charges. With $K_5$ determined by Eq.~\eqref{five}, the three finite terms left open by the matched constraints enter Eq.~\eqref{main} as
\begin{equation}\label{three}
 \nu^2 u^6\big[c_{62}w+(c_{72}+\nu c_{73})u\big],
 \qquad c_{im}=[\nu^m]P_i .
\end{equation}
In particular, the inverse transformation includes a contribution $-7K_6$ to $c_{72}$ (Sec.~S2). The coefficients are
\begin{align}
 c_{62}&=\frac{33016783434401}{6193152000}
 -\frac{259089852073}{660602880}\pi^2\notag\\
 &\quad-\frac{116073}{524288}\pi^4+\frac{2521}{32}\pi^2\ln 2\notag\\
 &\quad+\frac{45363}{64}\zeta(3)-\frac{234587373}{8388608}\Z ,\label{ca}\\
 c_{72}&=-\frac{8968409272373}{2064384000}
 +\frac{116307129811}{283115520}\pi^2\notag\\
 &\quad-\frac{4947753}{524288}\pi^4-\frac{17053}{96}\pi^2\ln 2\notag\\
 &\quad-\frac{77237}{64}\zeta(3)+\frac{436536659}{8388608}\Z ,\label{cb}\\
 c_{73}&=\frac{54050939}{37800}-\frac{6875129}{61440}\pi^2.\label{cc}
\end{align}

Here the two-centre integral in the velocity-dependent interaction evaluates to
\begin{equation}\label{zmain}
 \Z=64\beta(4)+\frac{8\pi^2}{3}\beta(2),
\end{equation}
where $\beta(z)=\sum_{n\ge0}(-1)^n/(2n+1)^z$ is the Dirichlet beta function. The coefficients in Eqs.~\eqref{ca}--\eqref{cc} are approximately $385.56225750$, $673.25494358$ and $325.51141315$, respectively. Only the quadratic mass terms contain $\Z$. The cubic mass term is a rational linear combination of unity and $\pi^2$.

In the spatial calculation we contract the subtrees sourced by a single body in its rest frame before joining the two fields. Tensor reduction then leaves scalar integrals with the two worldlines as fixed endpoints. Terms proportional to $\Z$ from seven source insertions cancel in $K_6$. The remaining integral comes from joining two currents with three source insertions each. Inversion about one endpoint reduces the integral to two angular variables, leading to Eq.~\eqref{zmain} (Sec.~S3). The closed form lies within the numerical bounds obtained from the integral.

\begin{table*}[t]
\caption{Local contributions to the circular binding energy and the near-circular frequency ratio at \mbox{6PN}, including lower-order iterations. For each column the entry in row $m$ multiplies $\nu^m$ in Eq.~\eqref{obs}. The two-centre integral is given in Eq.~\eqref{zmain}. The logarithms refer to a common, fixed matching scale $s$.}\label{tab:all}
\centering\small
\renewcommand{\arraystretch}{1.48}\setlength{\tabcolsep}{5pt}
\begin{tabular*}{.98\textwidth}{@{\extracolsep{\fill}}cll@{}}
\toprule
$m$ & $E_m$ & $H_m$\\\midrule
0 & $\frac{264627}{2048}$ & $\frac{168399}{16}$\\
1 & $\frac{384233417041}{87091200}-\frac{9118627045}{10616832}\pi^2+\frac{30809603}{1572864}\pi^4+\frac{1967284}{8505}L_N$
& $\frac{329929932461}{12700800}-\frac{10245894299}{1179648}\pi^2+\frac{7335303}{65536}\pi^4+\frac{1287518}{945}L_N$\\
2 & $\frac{1906333104983}{206438400}-\frac{50921165251}{84934656}\pi^2-\frac{93020521}{2359296}\pi^4-\frac{914782}{945}L_N$
& $\frac{1715794680443}{8601600}-\frac{17408116957}{1179648}\pi^2-\frac{6609111}{32768}\pi^4-\frac{86092}{105}L_N$\\
& $\quad-\frac{52195}{144}\pi^2\ln2-\frac{175307}{96}\zeta(3)+\frac{1110721073}{12582912}\Z$
& $\quad-\frac{6413}{4}\pi^2\ln2-\frac{49647}{8}\zeta(3)+\frac{177088173}{524288}\Z$\\
3 & $-\frac{16666790647}{3628800}+\frac{101801645}{221184}\pi^2-\frac{32384}{135}L_N$
& $-\frac{1840297531}{37800}+\frac{19349017}{4608}\pi^2-\frac{10176}{5}L_N$\\
4 & $\frac{28754891}{746496}-\frac{272855}{248832}\pi^2$ & $\frac{22991}{36}-\frac{1681}{96}\pi^2$\\
5 & $-\frac{5159}{497664}$ & $0$\\
6 & $-\frac{2717}{13436928}$ & $0$\\
\bottomrule
\end{tabular*}
\end{table*}

\prlsec{Binding energy and periastron advance}
The same velocity-dependent interaction can be probed arbitrarily close to a circular orbit. Consider the binding energy $\EE_{\rm circ}=(E_{\rm circ}-M)/\mu$~\cite{LeTiec:2011ab,LeTiec:2011dp,Barausse:2011dq,Pound:2019lzj,Blanchet:2019rjs} and the frequency ratio $\ke=\Omega_\phi/\Omega_r=-(\partial J_r/\partial J)_E$ in the limit of small eccentricity~\cite{LeTiec:2011bk,Barack:2010ny,Bernard:2016wrg,Bernard:2017ktp}. The periastron advances by $2\pi(\ke-1)$ per radial period.
Set $\Omega=\Omega_\phi$, $R_N=GM/x$, $a=r/R_N$, $q=\dot\phi/\Omega$ and $v=\dot r/\sqrt{x}$. For $f=\LL/x$ evaluated at $u=x/a$, $w=x(v^2+a^2q^2)$, $L_r=L_N+\ln a$ and $L_N=\ln(R_N/s)$, we solve $f_a=0$ at $q=1$, $v=0$. Eliminating the variation of $q$ at fixed angular momentum gives
\begin{equation}\label{orbital}
 \frac{\EE_{\rm circ}}{x}=f_q-f,\qquad
 \ke^{-2}=\frac{f_{aq}^2/f_{qq}-f_{aa}}{f_{vv}}.
\end{equation}
Table~\ref{tab:all} displays the coefficients defined by
\begin{equation}\label{obs}
 [x^7]\EE_{\rm circ}=\sum_m E_m\nu^m,\qquad
 [x^6]\ke=\sum_m H_m\nu^m ,
\end{equation}
with $L_N$ kept explicit and all lower-order iterations included. The $\nu^5$ and $\nu^6$ terms cancel in $\ke$ but survive in $\EE_{\rm circ}$.

Let $\delta$ denote a variation of only the three coefficients in Eq.~\eqref{three}. At fixed frequency, including the shift of the circular radius, Eq.~\eqref{orbital} gives
\begin{align*}
 \delta E_2&=\tfrac{11}{3}(\delta c_{62}+\delta c_{72}),\\
 \delta H_2&=27\,\delta c_{62}+21\,\delta c_{72}.
\end{align*}
The $G^7$ term cancels in the following combination. Using Eqs.~\eqref{responses} and \eqref{three}, we obtain
\begin{equation*}
 \delta H_2-\tfrac{63}{11}\delta E_2
 =16[\nu^2\tau^6D^3]\,\delta(J_r/J)=6\,\delta c_{62}.
\end{equation*}
This identity applies to the indicated variations at fixed $s$. The integral $\Z$ survives in both local coefficients $E_2$ and $H_2$. Its fate in the full observables remains open. At \mbox{5PM}, for example, Calabi--Yau periods present in individual integrals~\cite{Frellesvig:2023bbf,Klemm:2024wtd,Driesse:2024feo,Brammer:2025rqo} cancel in conservative observables~\cite{Bern:2026oqp}.
\prlsec{Consistency checks}
In the limit $\nu\to0$, the Hamiltonian reduces to the \mbox{6PN} expansion of the Schwarzschild Hamiltonian in isotropic coordinates,
\begin{equation}
 \HH_{\rm probe}=\frac{1-u/2}{1+u/2}
 \sqrt{1+\frac{Y}{(1+u/2)^4}}-1 .
\end{equation}
The orbital quantities reduce correspondingly to the expansions of $(1-2x)/\sqrt{1-3x}-1$ and $(1-6x)^{-1/2}$. At both mass fractions used in Eq.~\eqref{stations} the field calculation and the extremized velocity action reproduce the same logarithmic dependence,
\begin{align}
 [x^7]\partial_{L_N}\LL_{\rm circ}
 ={}&-\frac{2\nu}{2835}\big(92736\nu^2\notag\\
 &\qquad+374229\nu-89422\big) .
\end{align}
This tests the explicit \mbox{6PN} scale dependence and the iteration of the \mbox{4PN}~\cite{Jaranowski:2015lha,Bernard:2015njp,Bernard:2016wrg,Marchand:2017pir,Foffa:2019rdf,Foffa:2019yfl,Blumlein:2020pog} and \mbox{5PN}~\cite{Blumlein:2021txe,Porto:2026fsd} logarithms.

After matching the centre-of-mass variables, time scale and subtraction, we find agreement for all 64 nonzero entries of the velocity polynomials constrained by the PN and PM comparisons. The three finite coefficients in Eq.~\eqref{three} are determined here from the field calculation.

\begin{samepage}For the coefficient of $u^iw^{k+1-i}\nu^m L_r^0$ at $k$PN, let $\Delta c_{kim}$ be our value minus the PN result~\cite{Bini:2020wpo,Bini:2020nsb} in the same variables and prescription. Eliminating the lower-order ambiguities gives
\begin{align}
 \Delta c_{552}+\Delta c_{653}&=0,\notag\\
 2\Delta c_{552}-\Delta c_{562}+\Delta c_{663}&=0 .
\end{align}
\par\end{samepage}
Restoring the proper-time couplings reproduces the fixed-source $G^7$ potential~\cite{Brunello:2025gpf,Liu:2026sib}. The static solutions to all orders in $G$ at first and second self-force orders~\cite{Monteiro:2026xos,Liu:2026bpp} give the same $C_{26}$ and $C_{35}$. Section~S3 details these coefficients and the scope of the checks.

\prlsec{Discussion}
The local Hamiltonian in Table~\ref{tab:ham} connects scattering and bound motion in both directions. At $G^5$, recent scattering calculations~\cite{Bern:2025wyd,Driesse:2026qiz,Bern:2026ygf,Bini:2025vuk} and the separation of radiation effects~\cite{Dlapa:2026oyq,Brunello:2026mkv} allow us to check the $\nu^2$ term in the bound radial action. At $G^6$ and $G^7$ the bound calculation instead predicts low-velocity terms in the local deflection angle. Equation~\eqref{angle} translates $K_6$, $A_{72}$ and $A_{73}$ into benchmarks for future \mbox{6PM} and \mbox{7PM} calculations in the same tail prescription.

The circular binding energy depends on $c_{62}$ and $c_{72}$ only through their sum. A small radial oscillation lifts this degeneracy. Once the known contributions are subtracted, the energy and periastron advance in Table~\ref{tab:all} together isolate $c_{62}$. The same information is encoded in the coefficient of $D^3$ in the radial action, where $D$ is the squared Newtonian eccentricity. This links two ways of constraining effective-one-body potentials~\cite{Buonanno:1998gg,Damour:2015isa} with self-force data from circular~\cite{Detweiler:2008ft,LeTiec:2011ab,LeTiec:2011dp,Barausse:2011dq} and eccentric orbits~\cite{LeTiec:2015kgg,Bini:2016qtx,Bini:2015bfb,Hopper:2015icj}.

To compare Table~\ref{tab:ham} with the \mbox{6PN} potentials of Refs.~\cite{Bini:2020nsb,Bini:2020hmy,Bini:2020rzn}, one must first match the tail prescriptions. For the full binding energy and periastron advance, the dependence on the matching length $s$ must cancel against the complementary radiation terms, including lower-order iterations. This cancellation provides a check on the completion of the conservative dynamics.
\section{Acknowledgements}
We thank Bin Chen, Song He, Zhengwen Liu, and Canxin Shi for helpful discussions. We thank the Ant Ling team for their support in developing the AI agent framework and providing the underlying language models, which substantially accelerated the calculations and consistency checks presented in this work.
Y. F. was supported by the National Natural Science Foundation of
China under Grant No.~12405068 and by the Ningbo Science \& Technology Bureau under Grant No.~2024DJRC010009.
Y.Z.'s work is supported by the National Natural Science Foundation of China under Grant No.~12405086 and by the Ningbo Science \& Technology Bureau under Grant No.~2024DJRC010009.

\newcommand{\reftitle}[1]{} 

\bibliographystyle{apsrev4-2}

\bibliography{Refs}

@article{Damour:1999cr,
  author = {Damour, Thibault and Jaranowski, Piotr and Sch{\"a}fer, Gerhard},
  title = {{Dynamical invariants for general relativistic two-body systems at the third post-Newtonian approximation}},
  journal = {Phys. Rev. D},
  volume = {62},
  pages = {044024},
  year = {2000},
  doi = {10.1103/PhysRevD.62.044024},
  eprint = {gr-qc/9912092},
  archivePrefix = {arXiv},
  primaryClass = {gr-qc},
  url = {https://arxiv.org/abs/gr-qc/9912092v1}
}

@article{Bini:2017wfr,
  author = {Bini, Donato and Damour, Thibault},
  title = {{Gravitational scattering of two black holes at the fourth post-Newtonian approximation}},
  journal = {Phys. Rev. D},
  volume = {96},
  pages = {064021},
  year = {2017},
  doi = {10.1103/PhysRevD.96.064021},
  eprint = {1706.06877},
  archivePrefix = {arXiv},
  primaryClass = {gr-qc},
  url = {https://arxiv.org/abs/1706.06877v1}
}

@article{Kalin:2019rwq,
  author = {K{\"a}lin, Gregor and Porto, Rafael A.},
  title = {{From Boundary Data to Bound States}},
  journal = {JHEP},
  volume = {2020},
  number = {01},
  pages = {072},
  year = {2020},
  doi = {10.1007/JHEP01(2020)072},
  eprint = {1910.03008},
  archivePrefix = {arXiv},
  primaryClass = {hep-th},
  url = {https://arxiv.org/abs/1910.03008v4}
}

@article{Kalin:2019inp,
  author = {K{\"a}lin, Gregor and Porto, Rafael A.},
  title = {{From Boundary Data to Bound States II: Scattering Angle to Dynamical Invariants (with Twist)}},
  journal = {JHEP},
  volume = {2020},
  number = {02},
  pages = {120},
  year = {2020},
  doi = {10.1007/JHEP02(2020)120},
  eprint = {1911.09130},
  archivePrefix = {arXiv},
  primaryClass = {hep-th},
  url = {https://arxiv.org/abs/1911.09130v2}
}

@article{Westpfahl:1985tsl,
  author = {Westpfahl, Konradin},
  title = {{High-Speed Scattering of Charged and Uncharged Particles in General Relativity}},
  journal = {Fortschr. Phys.},
  volume = {33},
  pages = {417--493},
  year = {1985},
  doi = {10.1002/prop.2190330802}
}

@article{Ledvinka:2008tk,
  author = {Ledvinka, Tom{\'a}{\v s} and Sch{\"a}fer, Gerhard and Bi{\v c}{\'a}k, Ji{\v r}{\'i}},
  title = {{Relativistic Closed-Form Hamiltonian for Many-Body Gravitating Systems in the Post-Minkowskian Approximation}},
  journal = {Phys. Rev. Lett.},
  volume = {100},
  pages = {251101},
  year = {2008},
  doi = {10.1103/PhysRevLett.100.251101},
  eprint = {0807.0214},
  archivePrefix = {arXiv},
  primaryClass = {gr-qc},
  url = {https://arxiv.org/abs/0807.0214v1}
}

@article{Damour:2016gwp,
  author = {Damour, Thibault},
  title = {{Gravitational scattering, post-Minkowskian approximation and Effective One-Body theory}},
  journal = {Phys. Rev. D},
  volume = {94},
  pages = {104015},
  year = {2016},
  doi = {10.1103/PhysRevD.94.104015},
  eprint = {1609.00354},
  archivePrefix = {arXiv},
  primaryClass = {gr-qc},
  url = {https://arxiv.org/abs/1609.00354v1}
}

@article{Bern:2019nnu,
  author = {Bern, Zvi and Cheung, Clifford and Roiban, Radu and Shen, Chia-Hsien and Solon, Mikhail P. and Zeng, Mao},
  title = {{Scattering Amplitudes and the Conservative Hamiltonian for Binary Systems at Third Post-Minkowskian Order}},
  journal = {Phys. Rev. Lett.},
  volume = {122},
  pages = {201603},
  year = {2019},
  doi = {10.1103/PhysRevLett.122.201603},
  eprint = {1901.04424},
  archivePrefix = {arXiv},
  primaryClass = {hep-th},
  url = {https://arxiv.org/abs/1901.04424v1}
}

@article{Bern:2021yeh,
  author = {Bern, Zvi and Parra-Martinez, Julio and Roiban, Radu and Ruf, Michael S. and Shen, Chia-Hsien and Solon, Mikhail P. and Zeng, Mao},
  title = {{Scattering Amplitudes, the Tail Effect, and Conservative Binary Dynamics at $O(G^4)$}},
  journal = {Phys. Rev. Lett.},
  volume = {128},
  pages = {161103},
  year = {2022},
  doi = {10.1103/PhysRevLett.128.161103},
  eprint = {2112.10750},
  archivePrefix = {arXiv},
  primaryClass = {hep-th},
  url = {https://arxiv.org/abs/2112.10750v1}
}

@article{Dlapa:2021vgp,
  author = {Dlapa, Christoph and K{\"a}lin, Gregor and Liu, Zhengwen and Porto, Rafael A.},
  title = {{Conservative Dynamics of Binary Systems at Fourth Post-Minkowskian Order in the Large-eccentricity Expansion}},
  journal = {Phys. Rev. Lett.},
  volume = {128},
  pages = {161104},
  year = {2022},
  doi = {10.1103/PhysRevLett.128.161104},
  eprint = {2112.11296},
  archivePrefix = {arXiv},
  primaryClass = {hep-th},
  url = {https://arxiv.org/abs/2112.11296v2}
}

@article{Einstein:1938yz,
  author = {Einstein, A. and Infeld, L. and Hoffmann, B.},
  title = {{The Gravitational Equations and the Problem of Motion}},
  journal = {Ann. Math.},
  volume = {39},
  pages = {65--100},
  year = {1938},
  doi = {10.2307/1968714}
}

@article{deAndrade:2000gf,
  author = {de Andrade, Vanessa and Blanchet, Luc and Faye, Guillaume},
  title = {{Third post-Newtonian dynamics of compact binaries: Noetherian conserved quantities and equivalence between the harmonic-coordinate and ADM-Hamiltonian formalisms}},
  journal = {Class. Quantum Grav.},
  volume = {18},
  pages = {753--778},
  year = {2001},
  doi = {10.1088/0264-9381/18/5/301},
  eprint = {gr-qc/0011063},
  archivePrefix = {arXiv},
  primaryClass = {gr-qc},
  url = {https://arxiv.org/abs/gr-qc/0011063v2}
}

@article{Blanchet:2013haa,
  author = {Blanchet, Luc},
  title = {{Post-Newtonian Theory for Gravitational Waves}},
  journal = {Living Rev. Relativ.},
  volume = {27},
  pages = {4},
  year = {2024},
  doi = {10.1007/s41114-024-00050-z},
  eprint = {1310.1528},
  archivePrefix = {arXiv},
  primaryClass = {gr-qc},
  url = {https://arxiv.org/abs/1310.1528v6}
}

@article{Schafer:2018jfw,
  author = {Sch{\"a}fer, Gerhard and Jaranowski, Piotr},
  title = {{Hamiltonian formulation of general relativity and post-Newtonian dynamics of compact binaries}},
  journal = {Living Rev. Relativ.},
  volume = {27},
  pages = {2},
  year = {2024},
  doi = {10.1007/s41114-024-00048-7},
  eprint = {1805.07240},
  archivePrefix = {arXiv},
  primaryClass = {gr-qc},
  url = {https://arxiv.org/abs/1805.07240v5}
}

@article{Goldberger:2004jt,
  author = {Goldberger, Walter D. and Rothstein, Ira Z.},
  title = {{An Effective Field Theory of Gravity for Extended Objects}},
  journal = {Phys. Rev. D},
  volume = {73},
  pages = {104029},
  year = {2006},
  doi = {10.1103/PhysRevD.73.104029},
  eprint = {hep-th/0409156},
  archivePrefix = {arXiv},
  primaryClass = {hep-th},
  url = {https://arxiv.org/abs/hep-th/0409156v2}
}

@article{Levi:2018nxp,
  author = {Levi, Mich{\`e}le},
  title = {{Effective Field Theories of Post-Newtonian Gravity: A comprehensive review}},
  journal = {Rep. Prog. Phys.},
  volume = {83},
  pages = {075901},
  year = {2020},
  doi = {10.1088/1361-6633/ab12bc},
  eprint = {1807.01699},
  archivePrefix = {arXiv},
  primaryClass = {hep-th},
  url = {https://arxiv.org/abs/1807.01699v3}
}

@article{Kalin:2020mvi,
  author = {K{\"a}lin, Gregor and Porto, Rafael A.},
  title = {{Post-Minkowskian Effective Field Theory for Conservative Binary Dynamics}},
  journal = {JHEP},
  volume = {2020},
  number = {11},
  pages = {106},
  year = {2020},
  doi = {10.1007/JHEP11(2020)106},
  eprint = {2006.01184},
  archivePrefix = {arXiv},
  primaryClass = {hep-th},
  url = {https://arxiv.org/abs/2006.01184v1}
}

@article{Mogull:2020sak,
  author = {Mogull, Gustav and Plefka, Jan and Steinhoff, Jan},
  title = {{Classical black hole scattering from a worldline quantum field theory}},
  journal = {JHEP},
  volume = {2021},
  number = {02},
  pages = {048},
  year = {2021},
  doi = {10.1007/JHEP02(2021)048},
  eprint = {2010.02865},
  archivePrefix = {arXiv},
  primaryClass = {hep-th},
  url = {https://arxiv.org/abs/2010.02865v3}
}

@article{Bjerrum-Bohr:2018xdl,
  author = {Bjerrum-Bohr, N. E. J. and Damgaard, Poul H. and Festuccia, Guido and Plant{\'e}, Ludovic and Vanhove, Pierre},
  title = {{General Relativity from Scattering Amplitudes}},
  journal = {Phys. Rev. Lett.},
  volume = {121},
  pages = {171601},
  year = {2018},
  doi = {10.1103/PhysRevLett.121.171601},
  eprint = {1806.04920},
  archivePrefix = {arXiv},
  primaryClass = {hep-th},
  url = {https://arxiv.org/abs/1806.04920v2}
}

@article{Cheung:2018wkq,
  author = {Cheung, Clifford and Rothstein, Ira Z. and Solon, Mikhail P.},
  title = {{From Scattering Amplitudes to Classical Potentials in the Post-Minkowskian Expansion}},
  journal = {Phys. Rev. Lett.},
  volume = {121},
  pages = {251101},
  year = {2018},
  doi = {10.1103/PhysRevLett.121.251101},
  eprint = {1808.02489},
  archivePrefix = {arXiv},
  primaryClass = {hep-th},
  url = {https://arxiv.org/abs/1808.02489v2}
}

@article{Kosower:2018adc,
  author = {Kosower, David A. and Maybee, Ben and O'Connell, Donal},
  title = {{Amplitudes, Observables, and Classical Scattering}},
  journal = {JHEP},
  volume = {2019},
  number = {02},
  pages = {137},
  year = {2019},
  doi = {10.1007/JHEP02(2019)137},
  eprint = {1811.10950},
  archivePrefix = {arXiv},
  primaryClass = {hep-th},
  url = {https://arxiv.org/abs/1811.10950v1}
}

@article{Bern:2021dqo,
  author = {Bern, Zvi and Parra-Martinez, Julio and Roiban, Radu and Ruf, Michael S. and Shen, Chia-Hsien and Solon, Mikhail P. and Zeng, Mao},
  title = {{Scattering Amplitudes and Conservative Binary Dynamics at ${\cal O}(G^4)$}},
  journal = {Phys. Rev. Lett.},
  volume = {126},
  pages = {171601},
  year = {2021},
  doi = {10.1103/PhysRevLett.126.171601},
  eprint = {2101.07254},
  archivePrefix = {arXiv},
  primaryClass = {hep-th},
  url = {https://arxiv.org/abs/2101.07254v2}
}

@article{Dlapa:2021npj,
  author = {Dlapa, Christoph and K{\"a}lin, Gregor and Liu, Zhengwen and Porto, Rafael A.},
  title = {{Dynamics of Binary Systems to Fourth Post-Minkowskian Order from the Effective Field Theory Approach}},
  journal = {Phys. Lett. B},
  volume = {831},
  pages = {137203},
  year = {2022},
  doi = {10.1016/j.physletb.2022.137203},
  eprint = {2106.08276},
  archivePrefix = {arXiv},
  primaryClass = {hep-th},
  url = {https://arxiv.org/abs/2106.08276v2}
}

@article{Kalin:2022hph,
  author = {K{\"a}lin, Gregor and Neef, Jakob and Porto, Rafael A.},
  title = {{Radiation-Reaction in the Effective Field Theory Approach to Post-Minkowskian Dynamics}},
  journal = {JHEP},
  volume = {2023},
  number = {01},
  pages = {140},
  year = {2023},
  doi = {10.1007/JHEP01(2023)140},
  eprint = {2207.00580},
  archivePrefix = {arXiv},
  primaryClass = {hep-th},
  url = {https://arxiv.org/abs/2207.00580v1}
}

@article{Jakobsen:2022psy,
  author = {Jakobsen, Gustav Uhre and Mogull, Gustav and Plefka, Jan and Sauer, Benjamin},
  title = {{All Things Retarded: Radiation-Reaction in Worldline Quantum Field Theory}},
  journal = {JHEP},
  volume = {2022},
  number = {10},
  pages = {128},
  year = {2022},
  doi = {10.1007/JHEP10(2022)128},
  eprint = {2207.00569},
  archivePrefix = {arXiv},
  primaryClass = {hep-th},
  url = {https://arxiv.org/abs/2207.00569v3}
}

@article{Dlapa:2022lmu,
  author = {Dlapa, Christoph and K{\"a}lin, Gregor and Liu, Zhengwen and Neef, Jakob and Porto, Rafael A.},
  title = {{Radiation Reaction and Gravitational Waves at Fourth Post-Minkowskian Order}},
  journal = {Phys. Rev. Lett.},
  volume = {130},
  pages = {101401},
  year = {2023},
  doi = {10.1103/PhysRevLett.130.101401},
  eprint = {2210.05541},
  archivePrefix = {arXiv},
  primaryClass = {hep-th},
  url = {https://arxiv.org/abs/2210.05541v1}
}

@article{DiVecchia:2022piu,
  author = {Di Vecchia, Paolo and Heissenberg, Carlo and Russo, Rodolfo and Veneziano, Gabriele},
  title = {{Classical Gravitational Observables from the Eikonal Operator}},
  journal = {Phys. Lett. B},
  volume = {843},
  pages = {138049},
  year = {2023},
  doi = {10.1016/j.physletb.2023.138049},
  eprint = {2210.12118},
  archivePrefix = {arXiv},
  primaryClass = {hep-th},
  url = {https://arxiv.org/abs/2210.12118v1}
}

@article{Frellesvig:2023bbf,
  author = {Frellesvig, Hjalte and Morales, Roger and Wilhelm, Matthias},
  title = {{Calabi-Yau meets Gravity: A Calabi-Yau three-fold at fifth post-Minkowskian order}},
  journal = {Phys. Rev. Lett.},
  volume = {132},
  pages = {201602},
  year = {2024},
  doi = {10.1103/PhysRevLett.132.201602},
  eprint = {2312.11371},
  archivePrefix = {arXiv},
  primaryClass = {hep-th},
  url = {https://arxiv.org/abs/2312.11371v2}
}

@article{Klemm:2024wtd,
  author = {Klemm, Albrecht and Nega, Christoph and Sauer, Benjamin and Plefka, Jan},
  title = {{Calabi-Yau periods for black hole scattering in classical general relativity}},
  journal = {Phys. Rev. D},
  volume = {109},
  pages = {124046},
  year = {2024},
  doi = {10.1103/PhysRevD.109.124046},
  eprint = {2401.07899},
  archivePrefix = {arXiv},
  primaryClass = {hep-th},
  url = {https://arxiv.org/abs/2401.07899v3}
}

@article{Driesse:2024feo,
  author = {Driesse, Mathias and Jakobsen, Gustav Uhre and Klemm, Albrecht and Mogull, Gustav and Nega, Christoph and Plefka, Jan and Sauer, Benjamin and Usovitsch, Johann},
  title = {{Emergence of Calabi-Yau manifolds in high-precision black hole scattering}},
  journal = {Nature},
  volume = {641},
  pages = {603--607},
  year = {2025},
  doi = {10.1038/s41586-025-08984-2},
  eprint = {2411.11846},
  archivePrefix = {arXiv},
  primaryClass = {hep-th},
  url = {https://arxiv.org/abs/2411.11846v2}
}

@misc{Bern:2026oqp,
  author = {Bern, Zvi and Jackman, Avery and Mansfield, Gareth and Ruf, Michael S.},
  title = {{Classical Gravitational Scattering from the Ultraviolet and the Absence of Calabi-Yau Integrals in the Conservative Sector at $O(G^5)$}},
  year = {2026},
  doi = {10.1103/kw58-xz9l},
  eprint = {2603.15383},
  archivePrefix = {arXiv},
  primaryClass = {hep-th},
  url = {https://arxiv.org/abs/2603.15383v1},
  note = {Accepted by Phys. Rev. D}
}

@article{Damour:2014jta,
  author = {Damour, Thibault and Jaranowski, Piotr and Sch{\"a}fer, Gerhard},
  title = {{Nonlocal-in-time action for the fourth post-Newtonian conservative dynamics of two-body systems}},
  journal = {Phys. Rev. D},
  volume = {89},
  pages = {064058},
  year = {2014},
  doi = {10.1103/PhysRevD.89.064058},
  eprint = {1401.4548},
  archivePrefix = {arXiv},
  primaryClass = {gr-qc},
  url = {https://arxiv.org/abs/1401.4548v2}
}

@article{Galley:2015kus,
  author = {Galley, Chad R. and Leibovich, Adam K. and Porto, Rafael A. and Ross, Andreas},
  title = {{The tail effect in gravitational radiation-reaction: time non-locality and renormalization group evolution}},
  journal = {Phys. Rev. D},
  volume = {93},
  pages = {124010},
  year = {2016},
  doi = {10.1103/PhysRevD.93.124010},
  eprint = {1511.07379},
  archivePrefix = {arXiv},
  primaryClass = {gr-qc},
  url = {https://arxiv.org/abs/1511.07379v2}
}

@article{Foffa:2019eeb,
  author = {Foffa, Stefano and Sturani, Riccardo},
  title = {{Hereditary terms at next-to-leading order in two-body gravitational dynamics}},
  journal = {Phys. Rev. D},
  volume = {101},
  pages = {064033},
  year = {2020},
  doi = {10.1103/PhysRevD.101.064033},
  eprint = {1907.02869},
  archivePrefix = {arXiv},
  primaryClass = {gr-qc},
  url = {https://arxiv.org/abs/1907.02869v5},
  note = {Erratum, Phys. Rev. D 103, 089901 (2021)}
}

@article{Almeida:2021xwn,
  author = {Almeida, Gabriel Luz and Foffa, Stefano and Sturani, Riccardo},
  title = {{Tail contributions to gravitational conservative dynamics}},
  journal = {Phys. Rev. D},
  volume = {104},
  pages = {124075},
  year = {2021},
  doi = {10.1103/PhysRevD.104.124075},
  eprint = {2110.14146},
  archivePrefix = {arXiv},
  primaryClass = {gr-qc},
  url = {https://arxiv.org/abs/2110.14146v2}
}

@article{Damour:2016abl,
  author = {Damour, Thibault and Jaranowski, Piotr and Sch{\"a}fer, Gerhard},
  title = {{Conservative dynamics of two-body systems at the fourth post-Newtonian approximation of general relativity}},
  journal = {Phys. Rev. D},
  volume = {93},
  pages = {084014},
  year = {2016},
  doi = {10.1103/PhysRevD.93.084014},
  eprint = {1601.01283},
  archivePrefix = {arXiv},
  primaryClass = {gr-qc},
  url = {https://arxiv.org/abs/1601.01283v2}
}

@article{Cho:2021arx,
  author = {Cho, Gihyuk and K{\"a}lin, Gregor and Porto, Rafael A.},
  title = {{From Boundary Data to Bound States III: Radiative Effects}},
  journal = {JHEP},
  volume = {2022},
  number = {04},
  pages = {154},
  year = {2022},
  doi = {10.1007/JHEP04(2022)154},
  eprint = {2112.03976},
  archivePrefix = {arXiv},
  primaryClass = {hep-th},
  url = {https://arxiv.org/abs/2112.03976v2}
}

@article{Blanchet:2017rcn,
  author = {Blanchet, Luc and Le Tiec, Alexandre},
  title = {{First Law of Compact Binary Mechanics with Gravitational-Wave Tails}},
  journal = {Class. Quantum Grav.},
  volume = {34},
  pages = {164001},
  year = {2017},
  doi = {10.1088/1361-6382/aa79d7},
  eprint = {1702.06839},
  archivePrefix = {arXiv},
  primaryClass = {gr-qc},
  url = {https://arxiv.org/abs/1702.06839v2}
}

@article{Dlapa:2024cje,
  author = {Dlapa, Christoph and K{\"a}lin, Gregor and Liu, Zhengwen and Porto, Rafael A.},
  title = {{Local-in-time Conservative Binary Dynamics at Fourth Post-Minkowskian Order}},
  journal = {Phys. Rev. Lett.},
  volume = {132},
  pages = {221401},
  year = {2024},
  doi = {10.1103/PhysRevLett.132.221401},
  eprint = {2403.04853},
  archivePrefix = {arXiv},
  primaryClass = {hep-th},
  url = {https://arxiv.org/abs/2403.04853v2}
}

@article{Bini:2024tft,
  author = {Bini, Donato and Damour, Thibault},
  title = {{Fourth Post-Minkowskian Local-in-Time Conservative Dynamics of Binary Systems}},
  journal = {Phys. Rev. D},
  volume = {110},
  pages = {064005},
  year = {2024},
  doi = {10.1103/PhysRevD.110.064005},
  eprint = {2406.04878},
  archivePrefix = {arXiv},
  primaryClass = {gr-qc},
  url = {https://arxiv.org/abs/2406.04878v1}
}

@article{Driesse:2024xad,
  author = {Driesse, Mathias and Jakobsen, Gustav Uhre and Mogull, Gustav and Plefka, Jan and Sauer, Benjamin and Usovitsch, Johann},
  title = {{Conservative Black Hole Scattering at Fifth Post-Minkowskian and First Self-Force Order}},
  journal = {Phys. Rev. Lett.},
  volume = {132},
  pages = {241402},
  year = {2024},
  doi = {10.1103/PhysRevLett.132.241402},
  eprint = {2403.07781},
  archivePrefix = {arXiv},
  primaryClass = {hep-th},
  url = {https://arxiv.org/abs/2403.07781v3}
}

@article{Dlapa:2025biy,
  author = {Dlapa, Christoph and K{\"a}lin, Gregor and Liu, Zhengwen and Porto, Rafael A.},
  title = {{Local-in-Time Conservative Binary Dynamics at Fifth Post-Minkowskian and First Self-Force Orders}},
  journal = {Phys. Rev. Lett.},
  volume = {135},
  pages = {251401},
  year = {2025},
  doi = {10.1103/215k-27sj},
  eprint = {2506.20665},
  archivePrefix = {arXiv},
  primaryClass = {hep-th},
  url = {https://arxiv.org/abs/2506.20665v1}
}

@article{Bern:2025wyd,
  author = {Bern, Zvi and Herrmann, Enrico and Roiban, Radu and Ruf, Michael S. and Smirnov, Alexander V. and Smith, Sid and Zeng, Mao},
  title = {{Scattering Amplitudes and Conservative Binary Dynamics at $O(G^5)$ without Self-Force Truncation}},
  journal = {Phys. Rev. Lett.},
  volume = {137},
  pages = {021402},
  year = {2026},
  doi = {10.1103/zjcp-ssrw},
  eprint = {2512.23654},
  archivePrefix = {arXiv},
  primaryClass = {hep-th},
  url = {https://arxiv.org/abs/2512.23654v3}
}

@article{Driesse:2026qiz,
  author = {Driesse, Mathias and Jakobsen, Gustav Uhre and Mogull, Gustav and Nega, Christoph and Plefka, Jan and Sauer, Benjamin and Usovitsch, Johann},
  title = {{Conservative Black Hole Scattering at Fifth Post-Minkowskian and Second Self-Force Order}},
  journal = {Phys. Rev. Lett.},
  volume = {137},
  pages = {081402},
  year = {2026},
  doi = {10.1103/4dvk-nglx},
  eprint = {2601.16256},
  archivePrefix = {arXiv},
  primaryClass = {hep-th},
  url = {https://arxiv.org/abs/2601.16256v4}
}

@misc{Bern:2026ygf,
  author = {Bern, Zvi and Roiban, Radu and Ruf, Michael S. and Sergola, Matteo and Smith, Sid and Wilhelm, Matthias and Zeng, Mao},
  title = {{Binary Black Hole Dynamics at Fifth Order in Newton's Constant}},
  year = {2026},
  eprint = {2612.21281},
  archivePrefix = {arXiv},
  primaryClass = {hep-th},
  url = {https://arxiv.org/abs/2612.21281v1}
}

@article{Dlapa:2026oyq,
  author = {Dlapa, Christoph and K{\"a}lin, Gregor and Liu, Zhengwen and Porto, Rafael A.},
  title = {{Nonlocal-in-time tail effects in gravitational scattering to fifth Post-Minkowskian and tenth self-force orders}},
  journal = {Phys. Rev. D},
  volume = {114},
  pages = {024029},
  year = {2026},
  doi = {10.1103/wkp4-vy6g},
  eprint = {2604.25916},
  archivePrefix = {arXiv},
  primaryClass = {hep-th},
  url = {https://arxiv.org/abs/2604.25916v1}
}

@article{Bini:2025vuk,
  author = {Bini, Donato and Damour, Thibault},
  title = {{High Precision Black Hole Scattering: Tutti Frutti vs Worldline Effective Field Theory}},
  journal = {Phys. Rev. D},
  volume = {112},
  pages = {044002},
  year = {2025},
  doi = {10.1103/8ks7-2blq},
  eprint = {2504.20204},
  archivePrefix = {arXiv},
  primaryClass = {hep-th},
  url = {https://arxiv.org/abs/2504.20204v1}
}

@misc{Brunello:2026mkv,
  author = {Brunello, Giacomo},
  title = {{Far-Zone Gravitational Interactions at the Sixth Post-Newtonian Order}},
  year = {2026},
  eprint = {2610.42057},
  archivePrefix = {arXiv},
  primaryClass = {hep-th},
  url = {https://arxiv.org/abs/2610.42057v1}
}

@article{Almeida:2023yia,
  author = {Almeida, Gabriel Luz and M{\"u}ller, Alan and Foffa, Stefano and Sturani, Riccardo},
  title = {{Conservative binary dynamics from gravitational tail emission processes}},
  journal = {Phys. Rev. D},
  volume = {108},
  pages = {124010},
  year = {2023},
  doi = {10.1103/PhysRevD.108.124010},
  eprint = {2307.05327},
  archivePrefix = {arXiv},
  primaryClass = {gr-qc},
  url = {https://arxiv.org/abs/2307.05327v3}
}

@article{Henry:2023sdy,
  author = {Henry, Quentin and Larrouturou, Fran{\c c}ois},
  title = {{Conservative (failed)-tail effects at the fifth post-Newtonian order}},
  journal = {Phys. Rev. D},
  volume = {108},
  pages = {084048},
  year = {2023},
  doi = {10.1103/PhysRevD.108.084048},
  eprint = {2307.05860},
  archivePrefix = {arXiv},
  primaryClass = {gr-qc},
  url = {https://arxiv.org/abs/2307.05860v3}
}

@article{Porto:2024cwd,
  author = {Porto, Rafael A. and Riva, Massimiliano M. and Yang, Zixin},
  title = {{Nonlinear Gravitational Radiation Reaction: Failed Tail, Memories \& Squares}},
  journal = {JHEP},
  volume = {2025},
  number = {04},
  pages = {050},
  year = {2025},
  doi = {10.1007/JHEP04(2025)050},
  eprint = {2409.05860},
  archivePrefix = {arXiv},
  primaryClass = {gr-qc},
  url = {https://arxiv.org/abs/2409.05860v2}
}

@article{Almeida:2024lbv,
  author = {Almeida, Gabriel Luz and M{\"u}ller, Alan and Foffa, Stefano and Sturani, Riccardo},
  title = {{Gravitational memory contributions to waveform and effective action}},
  journal = {Phys. Rev. D},
  volume = {112},
  pages = {084077},
  year = {2025},
  doi = {10.1103/1ncd-r238},
  eprint = {2410.10565},
  archivePrefix = {arXiv},
  primaryClass = {gr-qc},
  url = {https://arxiv.org/abs/2410.10565v2}
}

@article{Almeida:2026clf,
  author = {Almeida, Gabriel Luz and M{\"u}ller, Alan and Foffa, Stefano and Sturani, Riccardo},
  title = {{Angular momentum tail contributions to compact binary dynamics}},
  journal = {Phys. Rev. D},
  volume = {114},
  pages = {064057},
  year = {2026},
  doi = {10.1103/bkxs-xs4j},
  eprint = {2603.20096},
  archivePrefix = {arXiv},
  primaryClass = {gr-qc},
  url = {https://arxiv.org/abs/2603.20096v2}
}

@article{Buonanno:1998gg,
  author = {Buonanno, A. and Damour, T.},
  title = {{Effective one-body approach to general relativistic two-body dynamics}},
  journal = {Phys. Rev. D},
  volume = {59},
  pages = {084006},
  year = {1999},
  doi = {10.1103/PhysRevD.59.084006},
  eprint = {gr-qc/9811091},
  archivePrefix = {arXiv},
  primaryClass = {gr-qc},
  url = {https://arxiv.org/abs/gr-qc/9811091v1}
}

@article{Damour:2015isa,
  author = {Damour, Thibault and Jaranowski, Piotr and Sch{\"a}fer, Gerhard},
  title = {{Fourth post-Newtonian effective one-body dynamics}},
  journal = {Phys. Rev. D},
  volume = {91},
  pages = {084024},
  year = {2015},
  doi = {10.1103/PhysRevD.91.084024},
  eprint = {1502.07245},
  archivePrefix = {arXiv},
  primaryClass = {gr-qc},
  url = {https://arxiv.org/abs/1502.07245v2}
}

@article{Detweiler:2008ft,
  author = {Detweiler, Steven},
  title = {{A consequence of the gravitational self-force for circular orbits of the Schwarzschild geometry}},
  journal = {Phys. Rev. D},
  volume = {77},
  pages = {124026},
  year = {2008},
  doi = {10.1103/PhysRevD.77.124026},
  eprint = {0804.3529},
  archivePrefix = {arXiv},
  primaryClass = {gr-qc},
  url = {https://arxiv.org/abs/0804.3529v1}
}

@article{LeTiec:2011ab,
  author = {Le Tiec, Alexandre and Blanchet, Luc and Whiting, Bernard F.},
  title = {{The First Law of Binary Black Hole Mechanics in General Relativity and Post-Newtonian Theory}},
  journal = {Phys. Rev. D},
  volume = {85},
  pages = {064039},
  year = {2012},
  doi = {10.1103/PhysRevD.85.064039},
  eprint = {1111.5378},
  archivePrefix = {arXiv},
  primaryClass = {gr-qc},
  url = {https://arxiv.org/abs/1111.5378v2}
}

@article{LeTiec:2011dp,
  author = {Le Tiec, Alexandre and Barausse, Enrico and Buonanno, Alessandra},
  title = {{Gravitational Self-Force Correction to the Binding Energy of Compact Binary Systems}},
  journal = {Phys. Rev. Lett.},
  volume = {108},
  pages = {131103},
  year = {2012},
  doi = {10.1103/PhysRevLett.108.131103},
  eprint = {1111.5609},
  archivePrefix = {arXiv},
  primaryClass = {gr-qc},
  url = {https://arxiv.org/abs/1111.5609v2}
}

@article{Barausse:2011dq,
  author = {Barausse, Enrico and Buonanno, Alessandra and Le Tiec, Alexandre},
  title = {{The complete non-spinning effective-one-body metric at linear order in the mass ratio}},
  journal = {Phys. Rev. D},
  volume = {85},
  pages = {064010},
  year = {2012},
  doi = {10.1103/PhysRevD.85.064010},
  eprint = {1111.5610},
  archivePrefix = {arXiv},
  primaryClass = {gr-qc},
  url = {https://arxiv.org/abs/1111.5610v2}
}

@article{LeTiec:2015kgg,
  author = {Le Tiec, Alexandre},
  title = {{First Law of Mechanics for Compact Binaries on Eccentric Orbits}},
  journal = {Phys. Rev. D},
  volume = {92},
  pages = {084021},
  year = {2015},
  doi = {10.1103/PhysRevD.92.084021},
  eprint = {1506.05648},
  archivePrefix = {arXiv},
  primaryClass = {gr-qc},
  url = {https://arxiv.org/abs/1506.05648v2}
}

@article{Bini:2016qtx,
  author = {Bini, Donato and Damour, Thibault and Geralico, Andrea},
  title = {{New gravitational self-force analytical results for eccentric orbits around a Schwarzschild black hole}},
  journal = {Phys. Rev. D},
  volume = {93},
  pages = {104017},
  year = {2016},
  doi = {10.1103/PhysRevD.93.104017},
  eprint = {1601.02988},
  archivePrefix = {arXiv},
  primaryClass = {gr-qc},
  url = {https://arxiv.org/abs/1601.02988v2}
}

@article{Jaranowski:2015lha,
  author = {Jaranowski, Piotr and Sch{\"a}fer, Gerhard},
  title = {{Derivation of local-in-time fourth post-Newtonian ADM Hamiltonian for spinless compact binaries}},
  journal = {Phys. Rev. D},
  volume = {92},
  pages = {124043},
  year = {2015},
  doi = {10.1103/PhysRevD.92.124043},
  eprint = {1508.01016},
  archivePrefix = {arXiv},
  primaryClass = {gr-qc},
  url = {https://arxiv.org/abs/1508.01016v2}
}

@article{Bernard:2015njp,
  author = {Bernard, Laura and Blanchet, Luc and Boh{\'e}, Alejandro and Faye, Guillaume and Marsat, Sylvain},
  title = {{Fokker action of non-spinning compact binaries at the fourth post-Newtonian approximation}},
  journal = {Phys. Rev. D},
  volume = {93},
  pages = {084037},
  year = {2016},
  doi = {10.1103/PhysRevD.93.084037},
  eprint = {1512.02876},
  archivePrefix = {arXiv},
  primaryClass = {gr-qc},
  url = {https://arxiv.org/abs/1512.02876v3}
}

@article{Bernard:2016wrg,
  author = {Bernard, Laura and Blanchet, Luc and Boh{\'e}, Alejandro and Faye, Guillaume and Marsat, Sylvain},
  title = {{Energy and periastron advance of compact binaries on circular orbits at the fourth post-Newtonian order}},
  journal = {Phys. Rev. D},
  volume = {95},
  pages = {044026},
  year = {2017},
  doi = {10.1103/PhysRevD.95.044026},
  eprint = {1610.07934},
  archivePrefix = {arXiv},
  primaryClass = {gr-qc},
  url = {https://arxiv.org/abs/1610.07934v2}
}

@article{Marchand:2017pir,
  author = {Marchand, Tanguy and Bernard, Laura and Blanchet, Luc and Faye, Guillaume},
  title = {{Ambiguity-Free Completion of the Equations of Motion of Compact Binary Systems at the Fourth Post-Newtonian Order}},
  journal = {Phys. Rev. D},
  volume = {97},
  pages = {044023},
  year = {2018},
  doi = {10.1103/PhysRevD.97.044023},
  eprint = {1707.09289},
  archivePrefix = {arXiv},
  primaryClass = {gr-qc},
  url = {https://arxiv.org/abs/1707.09289v2}
}

@article{Foffa:2019rdf,
  author = {Foffa, Stefano and Sturani, Riccardo},
  title = {{Conservative dynamics of binary systems to fourth Post-Newtonian order in the EFT approach I: Regularized Lagrangian}},
  journal = {Phys. Rev. D},
  volume = {100},
  pages = {024047},
  year = {2019},
  doi = {10.1103/PhysRevD.100.024047},
  eprint = {1903.05113},
  archivePrefix = {arXiv},
  primaryClass = {gr-qc},
  url = {https://arxiv.org/abs/1903.05113v2}
}

@article{Foffa:2019yfl,
  author = {Foffa, Stefano and Porto, Rafael A. and Rothstein, Ira and Sturani, Riccardo},
  title = {{Conservative dynamics of binary systems to fourth Post-Newtonian order in the EFT approach II: Renormalized Lagrangian}},
  journal = {Phys. Rev. D},
  volume = {100},
  pages = {024048},
  year = {2019},
  doi = {10.1103/PhysRevD.100.024048},
  eprint = {1903.05118},
  archivePrefix = {arXiv},
  primaryClass = {gr-qc},
  url = {https://arxiv.org/abs/1903.05118v2}
}

@article{Blumlein:2020pog,
  author = {Bl{\"u}mlein, J. and Maier, A. and Marquard, P. and Sch{\"a}fer, G.},
  title = {{Fourth post-Newtonian Hamiltonian dynamics of two-body systems from an effective field theory approach}},
  journal = {Nucl. Phys. B},
  volume = {955},
  pages = {115041},
  year = {2020},
  doi = {10.1016/j.nuclphysb.2020.115041},
  eprint = {2003.01692},
  archivePrefix = {arXiv},
  primaryClass = {gr-qc},
  url = {https://arxiv.org/abs/2003.01692v1}
}

@article{Bini:2019nra,
  author = {Bini, Donato and Damour, Thibault and Geralico, Andrea},
  title = {{Novel approach to binary dynamics: application to the fifth post-Newtonian level}},
  journal = {Phys. Rev. Lett.},
  volume = {123},
  pages = {231104},
  year = {2019},
  doi = {10.1103/PhysRevLett.123.231104},
  eprint = {1909.02375},
  archivePrefix = {arXiv},
  primaryClass = {gr-qc},
  url = {https://arxiv.org/abs/1909.02375v1}
}

@article{Bini:2020wpo,
  author = {Bini, Donato and Damour, Thibault and Geralico, Andrea},
  title = {{Binary dynamics at the fifth and fifth-and-a-half post-Newtonian orders}},
  journal = {Phys. Rev. D},
  volume = {102},
  pages = {024062},
  year = {2020},
  doi = {10.1103/PhysRevD.102.024062},
  eprint = {2003.11891},
  archivePrefix = {arXiv},
  primaryClass = {gr-qc},
  url = {https://arxiv.org/abs/2003.11891v1}
}

@article{Bini:2020nsb,
  author = {Bini, Donato and Damour, Thibault and Geralico, Andrea},
  title = {{Sixth post-Newtonian local-in-time dynamics of binary systems}},
  journal = {Phys. Rev. D},
  volume = {102},
  pages = {024061},
  year = {2020},
  doi = {10.1103/PhysRevD.102.024061},
  eprint = {2004.05407},
  archivePrefix = {arXiv},
  primaryClass = {gr-qc},
  url = {https://arxiv.org/abs/2004.05407v1}
}

@article{Bini:2020hmy,
  author = {Bini, Donato and Damour, Thibault and Geralico, Andrea},
  title = {{Sixth post-Newtonian nonlocal-in-time dynamics of binary systems}},
  journal = {Phys. Rev. D},
  volume = {102},
  pages = {084047},
  year = {2020},
  doi = {10.1103/PhysRevD.102.084047},
  eprint = {2007.11239},
  archivePrefix = {arXiv},
  primaryClass = {gr-qc},
  url = {https://arxiv.org/abs/2007.11239v1}
}

@article{Bini:2020rzn,
  author = {Bini, Donato and Damour, Thibault and Geralico, Andrea and Laporta, Stefano and Mastrolia, Pierpaolo},
  title = {{Gravitational scattering at the seventh order in $G$: nonlocal contribution at the sixth post-Newtonian accuracy}},
  journal = {Phys. Rev. D},
  volume = {103},
  pages = {044038},
  year = {2021},
  doi = {10.1103/PhysRevD.103.044038},
  eprint = {2012.12918},
  archivePrefix = {arXiv},
  primaryClass = {gr-qc},
  url = {https://arxiv.org/abs/2012.12918v1}
}

@article{Blumlein:2021txe,
  author = {Bl{\"u}mlein, J. and Maier, A. and Marquard, P. and Sch{\"a}fer, G.},
  title = {{The fifth-order post-Newtonian Hamiltonian dynamics of two-body systems from an effective field theory approach}},
  journal = {Nucl. Phys. B},
  volume = {983},
  pages = {115900},
  year = {2022},
  doi = {10.1016/j.nuclphysb.2022.115900},
  eprint = {2110.13822},
  archivePrefix = {arXiv},
  primaryClass = {gr-qc},
  url = {https://arxiv.org/abs/2110.13822v2},
  note = {Erratum, Nucl. Phys. B 985, 115991 (2022)}
}

@article{Porto:2026fsd,
  author = {Porto, Rafael A. and Riva, Massimiliano M.},
  title = {{Black Hole Dynamics at Fifth Post-Newtonian Order}},
  journal = {JHEP},
  volume = {2026},
  number = {09},
  pages = {075},
  year = {2026},
  doi = {10.1007/JHEP09(2026)075},
  eprint = {2604.09545},
  archivePrefix = {arXiv},
  primaryClass = {gr-qc},
  url = {https://arxiv.org/abs/2604.09545v3}
}

@article{Brunello:2025gpf,
  author = {Brunello, Giacomo and Mandal, Manoj K. and Mastrolia, Pierpaolo and Patil, Raj and Pegorin, Matteo and Ronca, Jonathan and Smith, Sid and Steinhoff, Jan and Torres Bobadilla, William J.},
  title = {{Six-loop gravitational interactions at the sixth post-Newtonian order}},
  journal = {Phys. Rev. Lett.},
  volume = {137},
  pages = {111401},
  year = {2026},
  doi = {10.1103/c2r3-cqtf},
  eprint = {2512.19498},
  archivePrefix = {arXiv},
  primaryClass = {hep-th},
  url = {https://arxiv.org/abs/2512.19498v2}
}

@misc{Liu:2026sib,
  author = {Liu, Zhengwen and Yuan, Xing-Bo},
  title = {{Gravity between two masses beyond Newton's law}},
  year = {2026},
  eprint = {2610.40462},
  archivePrefix = {arXiv},
  primaryClass = {hep-th},
  url = {https://arxiv.org/abs/2610.40462v1}
}

@article{Damour:2017ced,
  author = {Damour, Thibault and Jaranowski, Piotr},
  title = {{On the four-loop static contribution to the gravitational interaction potential of two point masses}},
  journal = {Phys. Rev. D},
  volume = {95},
  pages = {084005},
  year = {2017},
  doi = {10.1103/PhysRevD.95.084005},
  eprint = {1701.02645},
  archivePrefix = {arXiv},
  primaryClass = {gr-qc},
  url = {https://arxiv.org/abs/1701.02645v1}
}

@article{Foffa:2019hrb,
  author = {Foffa, Stefano and Mastrolia, Pierpaolo and Sturani, Riccardo and Sturm, Christian and Torres Bobadilla, William J.},
  title = {{Static two-body potential at fifth post-Newtonian order}},
  journal = {Phys. Rev. Lett.},
  volume = {122},
  pages = {241605},
  year = {2019},
  doi = {10.1103/PhysRevLett.122.241605},
  eprint = {1902.10571},
  archivePrefix = {arXiv},
  primaryClass = {gr-qc},
  url = {https://arxiv.org/abs/1902.10571v2}
}

@article{Blumlein:2019zku,
  author = {Bl{\"u}mlein, J. and Maier, A. and Marquard, P.},
  title = {{Five-Loop Static Contribution to the Gravitational Interaction Potential of Two Point Masses}},
  journal = {Phys. Lett. B},
  volume = {800},
  pages = {135100},
  year = {2020},
  doi = {10.1016/j.physletb.2019.135100},
  eprint = {1902.11180},
  archivePrefix = {arXiv},
  primaryClass = {gr-qc},
  url = {https://arxiv.org/abs/1902.11180v2}
}

@article{Brunello:2026anu,
  author = {Brunello, Giacomo and Mandal, Manoj K. and Mastrolia, Pierpaolo and Patil, Raj and Pegorin, Matteo and Smith, Sid and Steinhoff, Jan},
  title = {{All-order structure of static gravitational interactions and the seventh post-Newtonian potential}},
  journal = {Phys. Rev. Lett.},
  volume = {137},
  pages = {201401},
  year = {2026},
  doi = {10.1103/kcxq-7zsk},
  eprint = {2604.14134},
  archivePrefix = {arXiv},
  primaryClass = {hep-th},
  url = {https://arxiv.org/abs/2604.14134v2}
}

@misc{Monteiro:2026xos,
  author = {Monteiro, Ricardo},
  title = {{Exact static two-body gravitational potential at first self-force order}},
  year = {2026},
  eprint = {2611.03511},
  archivePrefix = {arXiv},
  primaryClass = {gr-qc},
  url = {https://arxiv.org/abs/2611.03511v2}
}

@misc{Liu:2026bpp,
  author = {Liu, Zhengwen and Zhang, Yong},
  title = {{Exact Static Potential at Second Self-Force Order in General Relativity: Elliptic Structure and Gauge Collapse}},
  year = {2026},
  eprint = {2612.37374},
  archivePrefix = {arXiv},
  primaryClass = {hep-th},
  url = {https://arxiv.org/abs/2612.37374v1}
}

@article{Damour:2001bu,
  author = {Damour, Thibault and Jaranowski, Piotr and Sch{\"a}fer, Gerhard},
  title = {{Dimensional regularization of the gravitational interaction of point masses}},
  journal = {Phys. Lett. B},
  volume = {513},
  pages = {147--155},
  year = {2001},
  doi = {10.1016/S0370-2693(01)00642-6},
  eprint = {gr-qc/0105038},
  archivePrefix = {arXiv},
  primaryClass = {gr-qc},
  url = {https://arxiv.org/abs/gr-qc/0105038v1}
}

@article{Blanchet:2003gy,
  author = {Blanchet, Luc and Damour, Thibault and Esposito-Farese, Gilles},
  title = {{Dimensional regularization of the third post-Newtonian dynamics of point particles in harmonic coordinates}},
  journal = {Phys. Rev. D},
  volume = {69},
  pages = {124007},
  year = {2004},
  doi = {10.1103/PhysRevD.69.124007},
  eprint = {gr-qc/0311052},
  archivePrefix = {arXiv},
  primaryClass = {gr-qc},
  url = {https://arxiv.org/abs/gr-qc/0311052v2}
}

@article{Beneke:1997zp,
  author = {Beneke, M. and Smirnov, V. A.},
  title = {{Asymptotic expansion of Feynman integrals near threshold}},
  journal = {Nucl. Phys. B},
  volume = {522},
  pages = {321},
  year = {1998},
  doi = {10.1016/S0550-3213(98)00138-2},
  eprint = {hep-ph/9711391},
  archivePrefix = {arXiv},
  primaryClass = {hep-ph},
  url = {https://arxiv.org/abs/hep-ph/9711391v1}
}

@article{Porto:2017dgs,
  author = {Porto, Rafael A. and Rothstein, Ira Z.},
  title = {{Apparent ambiguities in the post-Newtonian expansion for binary systems}},
  journal = {Phys. Rev. D},
  volume = {96},
  pages = {024062},
  year = {2017},
  doi = {10.1103/PhysRevD.96.024062},
  eprint = {1703.06433},
  archivePrefix = {arXiv},
  primaryClass = {gr-qc}
}

@article{Bernard:2017bvn,
  author = {Bernard, Laura and Blanchet, Luc and Boh{\'e}, Alejandro and Faye, Guillaume and Marsat, Sylvain},
  title = {{Dimensional regularization of the IR divergences in the Fokker action of point-particle binaries at the fourth post-Newtonian order}},
  journal = {Phys. Rev. D},
  volume = {96},
  pages = {104043},
  year = {2017},
  doi = {10.1103/PhysRevD.96.104043},
  eprint = {1706.08480},
  archivePrefix = {arXiv},
  primaryClass = {gr-qc},
  url = {https://arxiv.org/abs/1706.08480v4}
}

@article{Blanchet:2019rjs,
  author = {Blanchet, Luc and Foffa, Stefano and Larrouturou, Fran{\c c}ois and Sturani, Riccardo},
  title = {{Logarithmic tail contributions to the energy function of circular compact binaries}},
  journal = {Phys. Rev. D},
  volume = {101},
  pages = {084045},
  year = {2020},
  doi = {10.1103/PhysRevD.101.084045},
  eprint = {1912.12359},
  archivePrefix = {arXiv},
  primaryClass = {gr-qc},
  url = {https://arxiv.org/abs/1912.12359v2}
}

@article{Bjerrum-Bohr:2021wwt,
  author = {Bjerrum-Bohr, N. E. J. and Plant{\'e}, Ludovic and Vanhove, Pierre},
  title = {{Post-Minkowskian Radial Action from Soft Limits and Velocity Cuts}},
  journal = {JHEP},
  volume = {2022},
  number = {03},
  pages = {071},
  year = {2022},
  doi = {10.1007/JHEP03(2022)071},
  eprint = {2111.02976},
  archivePrefix = {arXiv},
  primaryClass = {hep-th},
  url = {https://arxiv.org/abs/2111.02976v3}
}

@article{Damour:2019lcq,
  author = {Damour, Thibault},
  title = {{Classical and quantum scattering in post-Minkowskian gravity}},
  journal = {Phys. Rev. D},
  volume = {102},
  pages = {024060},
  year = {2020},
  doi = {10.1103/PhysRevD.102.024060},
  eprint = {1912.02139},
  archivePrefix = {arXiv},
  primaryClass = {gr-qc},
  url = {https://arxiv.org/abs/1912.02139v3}
}

@article{Kalin:2020fhe,
  author = {K{\"a}lin, Gregor and Liu, Zhengwen and Porto, Rafael A.},
  title = {{Conservative Dynamics of Binary Systems to Third Post-Minkowskian Order from the Effective Field Theory Approach}},
  journal = {Phys. Rev. Lett.},
  volume = {125},
  pages = {261103},
  year = {2020},
  doi = {10.1103/PhysRevLett.125.261103},
  eprint = {2007.04977},
  archivePrefix = {arXiv},
  primaryClass = {hep-th},
  url = {https://arxiv.org/abs/2007.04977v2}
}

@article{Blumlein:2020znm,
  author = {Bl{\"u}mlein, J. and Maier, A. and Marquard, P. and Sch{\"a}fer, G.},
  title = {{Testing binary dynamics in gravity at the sixth post-Newtonian level}},
  journal = {Phys. Lett. B},
  volume = {807},
  pages = {135496},
  year = {2020},
  doi = {10.1016/j.physletb.2020.135496},
  eprint = {2003.07145},
  archivePrefix = {arXiv},
  primaryClass = {gr-qc}
}

@article{Blumlein:2021txj,
  author = {Bl{\"u}mlein, J. and Maier, A. and Marquard, P. and Sch{\"a}fer, G.},
  title = {{The 6th Post-Newtonian Potential Terms at $O(G_N^4)$}},
  journal = {Phys. Lett. B},
  volume = {816},
  pages = {136260},
  year = {2021},
  doi = {10.1016/j.physletb.2021.136260},
  eprint = {2101.08630},
  archivePrefix = {arXiv},
  primaryClass = {gr-qc},
  url = {https://arxiv.org/abs/2101.08630v1}
}

@article{Pound:2019lzj,
  author = {Pound, Adam and Wardell, Barry and Warburton, Niels and Miller, Jeremy},
  title = {{Second-order self-force calculation of the gravitational binding energy in compact binaries}},
  journal = {Phys. Rev. Lett.},
  volume = {124},
  pages = {021101},
  year = {2020},
  doi = {10.1103/PhysRevLett.124.021101},
  eprint = {1908.07419},
  archivePrefix = {arXiv},
  primaryClass = {gr-qc},
  url = {https://arxiv.org/abs/1908.07419v3}
}

@article{LeTiec:2011bk,
  author = {Le Tiec, Alexandre and Mrou{\'e}, Abdul H. and Barack, Leor and Buonanno, Alessandra and Pfeiffer, Harald P. and Sago, Norichika and Taracchini, Andrea},
  title = {{Periastron Advance in Black-Hole Binaries}},
  journal = {Phys. Rev. Lett.},
  volume = {107},
  pages = {141101},
  year = {2011},
  doi = {10.1103/PhysRevLett.107.141101},
  eprint = {1106.3278},
  archivePrefix = {arXiv},
  primaryClass = {gr-qc},
  url = {https://arxiv.org/abs/1106.3278v2}
}

@article{Barack:2010ny,
  author = {Barack, Leor and Damour, Thibault and Sago, Norichika},
  title = {{Precession effect of the gravitational self-force in a Schwarzschild spacetime and the effective one-body formalism}},
  journal = {Phys. Rev. D},
  volume = {82},
  pages = {084036},
  year = {2010},
  doi = {10.1103/PhysRevD.82.084036},
  eprint = {1008.0935},
  archivePrefix = {arXiv},
  primaryClass = {gr-qc},
  url = {https://arxiv.org/abs/1008.0935v1}
}

@article{Ross:2012fc,
  author = {Ross, Andreas},
  title = {{Multipole expansion at the level of the action}},
  journal = {Phys. Rev. D},
  volume = {85},
  pages = {125033},
  year = {2012},
  doi = {10.1103/PhysRevD.85.125033},
  eprint = {1202.4750},
  archivePrefix = {arXiv},
  primaryClass = {gr-qc},
  url = {https://arxiv.org/abs/1202.4750v2}
}

@article{Amalberti:2023ohj,
  author = {Amalberti, Loris and Larrouturou, Fran{\c c}ois and Yang, Zixin},
  title = {{Multipole expansion at the level of the action in $d$-dimensions}},
  journal = {Phys. Rev. D},
  volume = {109},
  pages = {104027},
  year = {2024},
  doi = {10.1103/PhysRevD.109.104027},
  eprint = {2312.02868},
  archivePrefix = {arXiv},
  primaryClass = {gr-qc},
  url = {https://arxiv.org/abs/2312.02868v2}
}

@unpublished{Fang:6PNcompanion,
  author = {Fang, Yun and Lu, Xingyu and Xu, Huan and Yang, Yuchen and Zhang, Yong},
  note = {in preparation}
}

@article{Foffa:2011np,
  author = {Foffa, S. and Sturani, R.},
  title = {{Tail terms in gravitational radiation reaction via effective field theory}},
  journal = {Phys. Rev. D},
  volume = {87},
  pages = {044056},
  year = {2013},
  doi = {10.1103/PhysRevD.87.044056},
  eprint = {1111.5488},
  archivePrefix = {arXiv},
  primaryClass = {gr-qc},
  url = {https://arxiv.org/abs/1111.5488v2}
}

@article{Jaranowski:2013lca,
  author = {Jaranowski, Piotr and Sch{\"a}fer, Gerhard},
  title = {{Dimensional regularization of local singularities in the 4th post-Newtonian two-point-mass Hamiltonian}},
  journal = {Phys. Rev. D},
  volume = {87},
  pages = {081503},
  year = {2013},
  doi = {10.1103/PhysRevD.87.081503},
  eprint = {1303.3225},
  archivePrefix = {arXiv},
  primaryClass = {gr-qc},
  url = {https://arxiv.org/abs/1303.3225v1}
}

@article{Bern:2019crd,
  author = {Bern, Zvi and Cheung, Clifford and Roiban, Radu and Shen, Chia-Hsien and Solon, Mikhail P. and Zeng, Mao},
  title = {{Black Hole Binary Dynamics from the Double Copy and Effective Theory}},
  journal = {JHEP},
  volume = {2019},
  number = {10},
  pages = {206},
  year = {2019},
  doi = {10.1007/JHEP10(2019)206},
  eprint = {1908.01493},
  archivePrefix = {arXiv},
  primaryClass = {hep-th},
  url = {https://arxiv.org/abs/1908.01493v2}
}

@article{Manohar:2006nz,
  author = {Manohar, Aneesh V. and Stewart, Iain W.},
  title = {{The Zero-Bin and Mode Factorization in Quantum Field Theory}},
  journal = {Phys. Rev. D},
  volume = {76},
  pages = {074002},
  year = {2007},
  doi = {10.1103/PhysRevD.76.074002},
  eprint = {hep-ph/0605001},
  archivePrefix = {arXiv},
  primaryClass = {hep-ph},
  url = {https://arxiv.org/abs/hep-ph/0605001v4}
}

@article{Bernard:2017ktp,
  author = {Bernard, Laura and Blanchet, Luc and Faye, Guillaume and Marchand, Tanguy},
  title = {{Center-of-Mass Equations of Motion and Conserved Integrals of Compact Binary Systems at the Fourth Post-Newtonian Order}},
  journal = {Phys. Rev. D},
  volume = {97},
  pages = {044037},
  year = {2018},
  doi = {10.1103/PhysRevD.97.044037},
  eprint = {1711.00283},
  archivePrefix = {arXiv},
  primaryClass = {gr-qc},
  url = {https://arxiv.org/abs/1711.00283v2}
}

@article{Brammer:2025rqo,
  author = {Brammer, Daniel and Frellesvig, Hjalte and Morales, Roger and Wilhelm, Matthias},
  title = {{Classification of Feynman integral geometries for black-hole scattering at 5PM order}},
  journal = {JHEP},
  volume = {2025},
  number = {10},
  pages = {212},
  year = {2025},
  doi = {10.1007/JHEP10(2025)212},
  eprint = {2505.10274},
  archivePrefix = {arXiv},
  primaryClass = {hep-th},
  url = {https://arxiv.org/abs/2505.10274v2}
}

@article{Bini:2015bfb,
  author = {Bini, Donato and Damour, Thibault and Geralico, Andrea},
  title = {{Confirming and improving post-Newtonian and effective-one-body results from self-force computations along eccentric orbits around a Schwarzschild black hole}},
  journal = {Phys. Rev. D},
  volume = {93},
  pages = {064023},
  year = {2016},
  doi = {10.1103/PhysRevD.93.064023},
  eprint = {1511.04533},
  archivePrefix = {arXiv},
  primaryClass = {gr-qc},
  url = {https://arxiv.org/abs/1511.04533v1}
}

@article{Hopper:2015icj,
  author = {Hopper, Seth and Kavanagh, Chris and Ottewill, Adrian C.},
  title = {{Analytic self-force calculations in the post-Newtonian regime: eccentric orbits on a Schwarzschild background}},
  journal = {Phys. Rev. D},
  volume = {93},
  pages = {044010},
  year = {2016},
  doi = {10.1103/PhysRevD.93.044010},
  eprint = {1512.01556},
  archivePrefix = {arXiv},
  primaryClass = {gr-qc},
  url = {https://arxiv.org/abs/1512.01556v2}
}

@article{Bjerrum-Bohr:2019kec,
  author = {Bjerrum-Bohr, N. E. J. and Cristofoli, Andrea and Damgaard, Poul H.},
  title = {{Post-Minkowskian Scattering Angle in Einstein Gravity}},
  journal = {JHEP},
  volume = {2020},
  number = {08},
  pages = {038},
  year = {2020},
  doi = {10.1007/JHEP08(2020)038},
  eprint = {1910.09366},
  archivePrefix = {arXiv},
  primaryClass = {hep-th},
  url = {https://arxiv.org/abs/1910.09366v2}
}

\clearpage
\onecolumngrid

\begin{center}
{\large\bfseries SUPPLEMENTAL MATERIAL}
\end{center}

\makeatletter
\renewcommand{\section}{\@startsection{section}{1}{\z@}
  {9pt plus 2pt minus 2pt}{6pt}{\normalfont\small\bfseries\centering}}
\renewcommand{\subsection}{\@startsection{subsection}{2}{\z@}
  {8pt plus 2pt minus 2pt}{4pt}{\normalfont\small\bfseries\centering}}
\makeatother

\appendix
\spaceset
\setcounter{secnumdepth}{2}
\setcounter{equation}{0}
\renewcommand{\thesection}{S\arabic{section}}
\renewcommand{\thesubsection}{\thesection.\arabic{subsection}}
\renewcommand{\theequation}{\thesection.\arabic{equation}}
\renewcommand{\theHequation}{supp.\arabic{section}.\arabic{equation}}
\makeatletter
\let\p@subsection\@empty
\makeatother

\section{Closed-form coefficients of the 6PN action}
For each monomial $u^iw^{7-i}$ in Eq.~\eqref{main}, write $P_i=R_i^{\rm rat}+\pi^2 S_i+D_i$.
The column headed by $\nu^m$ gives its coefficient. A dash and all omitted entries denote zero. In particular $D_0=\cdots=D_5=0$.
\par\smallskip\noindent\textbf{Rational terms $R_i^{\rm rat}$}
\par\nobreak\begingroup\centering\footnotesize\setlength{\tabcolsep}{5pt}\renewcommand{\arraystretch}{1.06}
\begin{tabular*}{0.98\linewidth}{@{\extracolsep{\fill}}crrrr@{}}\toprule
$i$ & $1$ & $\nu$ & $\nu^{2}$ & $\nu^{3}$\\ \midrule
0 & $33/2048$ & $-991/2048$ & $12009/2048$ & $-9475/256$\\
1 & $483/1024$ & $-9$ & $66$ & $-216$\\
2 & $623/128$ & $-26585/512$ & $97639/512$ & $-41637/256$\\
3 & $10675/512$ & $-2602199/23040$ & $3281953/17920$ & $10837/640$\\
4 & $8485/256$ & $-345791347/2116800$ & $132802343/604800$ & $13193657/604800$\\
5 & $1589/128$ & $1761573797/16464000$ & $1777416163/1008000$ & $-6147223/8400$\\
6 & $1/4$ & $154400543221/111132000$ & $33016783434401/6193152000$ & $-103283141/75600$\\
7 & $1/64$ & $-66707969563/31752000$ & $-8968409272373/2064384000$ & $54050939/37800$\\
\bottomrule\end{tabular*}\par\endgroup
\par\nobreak\begingroup\centering\footnotesize\setlength{\tabcolsep}{5pt}\renewcommand{\arraystretch}{1.06}
\begin{tabular*}{0.98\linewidth}{@{\extracolsep{\fill}}crrr@{}}\toprule
$i$ & $\nu^{4}$ & $\nu^{5}$ & $\nu^{6}$\\ \midrule
0 & $132153/1024$ & $-484561/2048$ & $365893/2048$\\
1 & $873/4$ & $364$ & $-728$\\
2 & $-23289/64$ & $46349/512$ & $565915/512$\\
3 & $31863/512$ & $-67933/256$ & $-756$\\
4 & $-1325/12$ & $1649/32$ & $27819/128$\\
5 & $19093/256$ & $347/128$ & $-17$\\
6 & $223/24$ & $-1/32$ & $-3/32$\\
7 & $3689/96$ & $-7/16$ & \textendash\\
\bottomrule\end{tabular*}\par\endgroup
\par\smallskip\noindent\textbf{Coefficients $S_i$ of $\pi^2$}
\par\nobreak\begingroup\centering\footnotesize\setlength{\tabcolsep}{5pt}\renewcommand{\arraystretch}{1.06}
\begin{tabular*}{0.98\linewidth}{@{\extracolsep{\fill}}crrrr@{}}\toprule
$i$ & $\nu$ & $\nu^{2}$ & $\nu^{3}$ & $\nu^{4}$\\ \midrule
4 & $65631697/8388608$ & $-397753/24576$ & $21137/4096$ & $287/64$\\
5 & $-2370444911/58720256$ & $-183712027/1146880$ & $33159641/491520$ & $-4551/1024$\\
6 & $-23420191001/165150720$ & $-259089852073/660602880$ & $8513321/61440$ & $-41/64$\\
7 & $5018970821/28311552$ & $116307129811/283115520$ & $-6875129/61440$ & $-287/128$\\
\bottomrule\end{tabular*}\par\endgroup
\par\smallskip\noindent\textbf{Scale logarithms $Q_i$}
\par\nobreak\begingroup\centering\footnotesize\setlength{\tabcolsep}{5pt}\renewcommand{\arraystretch}{1.06}
\begin{tabular*}{0.98\linewidth}{@{\extracolsep{\fill}}crrr@{}}\toprule
$i$ & $\nu$ & $\nu^{2}$ & $\nu^{3}$\\ \midrule
4 & $-61703/2520$ & $1643/42$ & $-148/5$\\
5 & $3332867/29400$ & $-7753/300$ & $77/10$\\
6 & $-5459011/33075$ & $-435983/1575$ & $-436/15$\\
7 & $-2133917/14175$ & $-383408/1575$ & $-596/15$\\
\bottomrule\end{tabular*}\par\endgroup
\par\smallskip\noindent\textbf{Remaining terms $D_i$}
\small\spaceset\begin{align*}
D_6={}&-\frac{45303}{1048576}\pi^4\nu+\nu^2\left(-\frac{234587373}{8388608}\Z-\frac{116073}{524288}\pi^4
 +\frac{2521}{32}\pi^2\ln 2+\frac{45363}{64}\zeta(3)\right),\\[3pt]
D_7={}&\frac{5647049}{1048576}\pi^4\nu+\nu^2\left(\frac{436536659}{8388608}\Z
 -\frac{4947753}{524288}\pi^4-\frac{17053}{96}\pi^2\ln 2-\frac{77237}{64}\zeta(3)\right).
\end{align*}
Here $\Z=64\beta(4)+(8\pi^2/3)\beta(2)=87.39969947019850200512\ldots$. Its derivation is given in Sec.~S3. The finite terms in Eqs.~\eqref{ca}--\eqref{cc} are already included here.
\small\spaceset\subsection{Radial coefficients before conversion}
For the normalized scattering characteristic of Eq.~\eqref{norm}, the four finite parts at $L_i=0$ are
\begin{align}
 K_5&=\frac{1912766797}{1612800}-\frac{6230951}{53760}\pi^2,\label{four}\\
 K_6&=\label{ksix}\frac{24668355303149}{1238630400}-\frac{35116247747}{18874368}\pi^2
 -\frac{116073}{524288}\pi^4 +\frac{2521}{32}\pi^2\ln2+\frac{45363}{64}\zeta(3)-\frac{234587373}{8388608}\Z,\\
 A_{72}&=\frac{3453957863761}{30965760}-\frac{72194782241}{7077888}\pi^2
 -\frac{720033}{65536}\pi^4+\frac{2243}{6}\pi^2\ln2+\frac{15019}{4}\zeta(3)-\frac{150696869}{1048576}\Z,\\
 A_{73}&=-\frac{478684307}{241920}+\frac{608683}{3072}\pi^2.\label{last}
\end{align}
The respective slopes in $L_i$ are $-868/75,-6131/63,-37364/315,-136/3$. \normalsize\spaceset\linespread{1.00}\selectfont\spaceset
\newpage
\section{Subtraction and inversion at fixed charges}
\linespread{.96}\small\spaceset
\setlength{\abovedisplayskip}{3pt plus 1pt minus 1pt}
\setlength{\belowdisplayskip}{3pt plus 1pt minus 1pt}
\setlength{\abovedisplayshortskip}{1pt}
\setlength{\belowdisplayshortskip}{2pt}
\subsection{Field convention}
We use $G_d=G(d-1)\Omega_d\ell^\epsilon/(8\pi)$ with $\Omega_d=2\pi^{d/2}/\Gamma(d/2)$. The dimensional length $\ell$ is independent of $s$. Each potential propagator is expanded as $\sum_{n\ge0}\omega^{2n}/(\mathbf k^2)^{1+n}$ with the frequency of the whole emitting subtree. In the exterior problem the mass dipole vanishes at the energy centre. For the additive metric perturbation, couple electric moments of rank $l$ to $\partial_{L-2}(-R^{(1)}_{0i0j})/l!$, with $L$ a multi-index, and the tangential magnetic $(l,1)$ moments to the curl with normalization $2l/[(l+1)l!]$~\cite{Ross:2012fc,Almeida:2021xwn,Amalberti:2023ohj}. Use flat linearized curvature without inverse-propagator improvements. At first Born order
\begin{equation}
 \mathcal B_E=\tfrac12 V_3[h_E,D_Fj_{\rm rad},D_Fj_{\rm rad}],\qquad
 D_F(\omega,\mathbf k)=(\mathbf k^2-\omega^2-i0)^{-1}
\end{equation}
in scalar notation. Here $V_3$ is the polarized cubic metric vertex, $h_E$ the energy monopole and $j_{\rm rad}$ the matched multipole source. Take the real part after contracting both Feynman lines. In centre-of-mass time we use
\begin{equation}
 {\cal P}_{2s}F(t)=\int_0^\infty\frac{\dd a}{a}
 [F(t+a)+F(t-a)-2F(t)\Theta(2s-a)] .
\end{equation}

For a scattering orbit, $I_{\rm Pf}=-2GE\int_0^\infty [\gamma_{\rm E}+\ln(2s\omega)](\dd E_{\rm rad}/\dd\omega)\,\dd\omega$, where the spectrum integrates to the radiated energy. Differentiate the moments before taking $\omega\to0$.

\subsection{Radial characteristic}
At fixed $E,J$, solve $2w\LL_w-\LL=(h-1)/\nu$ for $w$ iteratively~\cite{Bjerrum-Bohr:2019kec} and form $Y=\mathbf p^2/\mu^2=w(2\LL_w)^2$. Then $h^2Y=y$ at infinity. Set $v=b/r$, $g=h^2Y/y-1$ and $u=(GM/b)v$. The two-leg interaction integral is
\begin{equation}
 \frac{\sqrt y\,I}{\mu b}=\frac{2y}{h}\FP\int_0^{v_{\rm turn}}
 \frac{\dd v}{v^2}\sqrt{1-v^2+g}.
\end{equation}
At $d=3$ the integrand begins with $v^{-2}+g_1/(2v)$ for $g=g_1v+O(v^2)$. Remove the free and common Coulomb primitives on both oriented cuts, including the fixed-charge boundary form and higher-derivative endpoint terms. Take the cuts to infinity at positive $\epsilon$ before Laurent expansion. Continue about the moving turn. At PM order $i$, the weight of $g^n$ after extracting $y/h$ and dividing by $\beta_i$ is
$\binom{1/2}{n}\Bf((i-1-a)/2,3/2-n)/\beta_i$.
Differentiate in $a$ at zero to insert $-\ln v$. After subtracting lower-order iterations and the known logarithms, the response to shifts of $P_4,\ldots,P_7$ at fixed mass power is
\begin{equation}\label{tri}
 T=\begin{pmatrix}1&0&0&0\\9&1&0&0\\40&8&1&0\\231/2&63/2&7&1\end{pmatrix},
 \qquad {\bf 1}^{\mathsf T}T^{-1}=\left(-32,\frac{35}{2},-6,1\right).
\end{equation}
An insertion at $u^a w^{7-a}$ first contributes at PM order $a$. At fixed $\nu^2$, with the order-four term held fixed, inversion of Eq.~\eqref{tri} gives
\begin{equation}
 \begin{pmatrix}\delta c_{52}\\ \delta c_{62}\\ \delta c_{72}\end{pmatrix}
 =\begin{pmatrix}1&0&0\\-8&1&0\\49/2&-7&1\end{pmatrix}
 \begin{pmatrix}\delta K_5\\ \delta K_6\\ \delta A_{72}\end{pmatrix}.
\end{equation}

With $K_5$ fixed, the finite conversion to the coefficients in the Letter is
\begin{align*}
 c_{62}&=K_6-\frac{393785719}{27000}+\frac{631496627}{430080}\pi^2,\\
 c_{72}&=A_{72}-7K_6+\frac{1138247148757}{48384000}-\frac{296487671}{122880}\pi^2,\\
 c_{73}&=A_{73}+\frac{589007369}{172800}-\frac{19048789}{61440}\pi^2.
\end{align*}
\par\noindent\textit{Scattering check.} Set $p_\infty=\sqrt y$ and $L_b=\ln(b/s)$. At $\nu^2 y^6(GM/b)^5$ in $y^5\chi/(2h)$ the potential plus single-tail term~\cite{Brunello:2026mkv} and the reference tail~\cite{Dlapa:2026oyq} are
\begin{align*}
 T_5&=\tfrac{66871979399}{21168000}-\tfrac{6230951}{20160}\pi^2-\tfrac{6944}{225}\ln(2p_\infty),&
 W_5&=\tfrac{6944}{225}(L_b-2\ln2-\ln p_\infty)+\tfrac{2392408}{165375}.
\end{align*}
With $L_5=L_b+5/6-\ln2$, $T_5-W_5=(\beta_5/2)(4-\partial_{L_5})\mathcal K_{52}$ reproduces Eq.~\eqref{five}.
\subsection{Bound projections}
At fixed $E,J$, $J_r/(Jh)=\int_{U_-}^{U_+}\sqrt{Y/\tau-U^2/h^2}\,\dd U/(\pi U^2)$. For the $G^5$ projection at $\ln[GM/(\tau s)]=0$ the field value and the prediction at $K_5=0$ give
\[
 \left(\tfrac{222438346451}{508032000}-\tfrac{21972569}{215040}\pi^2\right)
 -\left(-\tfrac{95020798651}{127008000}+\tfrac{28107}{2048}\pi^2\right)=K_5 .
\]
For $G^6$ set $\ell\tau=GM$, $B=U^{1+\epsilon}$ and $M_j=[D^j]\int_{U_-}^{U_+}B^7\dd U/(\pi U^2\sqrt{D-1+2B-U^2})$. Before taking finite parts apply $\mathcal P_j=[D^j]-(M_j/M_0)[D^0]$, with
\[
 \frac{M_3}{M_0}=\frac{125}{384}\epsilon+\frac{18703}{5760}\epsilon^2+O(\epsilon^3),\qquad
 \frac{M_2}{M_0}=\frac{15}{8}+\frac{89}{8}\epsilon+\frac{1241}{256}\epsilon^2+O(\epsilon^3).
\]
At $\nu=2/9$, $\mathcal P_3$ gives the response $1/54$ in the Letter. For $\mathcal P_2$ we extract $[\nu^2\tau^6]J_r/(Jh)$ by integrating the field contributions anew. The double poles cancel and the potential and wave residues are $+163853/84$ and $-163853/84$. The field value $F_2$ and the prediction $O_2$ at $K_6=0$ have the same slope $-163853/42$ in $\ln[GM/(\tau s)]$. With $K_5$ fixed, the response is $51/8-15/8=9/2$. Thus $2(F_2-O_2)/9$ reproduces Eq.~\eqref{ksix} exactly.
\newpage
\linespread{1}\normalsize\spaceset
\section{Analytic reduction and consistency tests}
\subsection{Two-centre integral}
Let $|\mathbf e|=1$, $r=|Y|$, $h_1=|Y-\mathbf e|$. The normalization in Eq.~\eqref{zmain} is
\begin{equation}
 \Z=\frac1{\pi^2}\int_{\mathbb R^3\times\mathbb R^3}
 \frac{\dd^3X\,\dd^3Y}{|X|^2|X-\mathbf e|\,|X-Y|\,|Y|\,|Y-\mathbf e|^2}.
\end{equation}
For $\Phi(Y)=\int_0^1\ln(rv^2)\,\dd v/|\mathbf e-v^2Y|$ the Laplacian of the integrand is $r^{-2}\partial_v(v/|\mathbf e-v^2Y|)$. The logarithm vanishes on the Coulomb delta function. Hence $\Delta\Phi=1/(r^2h_1)$, and the decaying Green function gives $\Z=-(4/\pi)\int\Phi\,\dd^3Y/(rh_1^2)$. Inverting $r>1$ with $\Phi(r,\hat Y)=\Phi(1/r,\hat Y)/r$, integrating over angles and setting $v=\sin a$, $rv=\sin b$ yields
\begin{equation}
 \Z=8\int_{0<b<a<\pi/2}
 (\csc a+\csc b)\ln\frac{1}{\sin a\sin b}\,
 \ln\frac{\sin(a+b)}{\sin(a-b)}\,\dd a\,\dd b .
\end{equation}
Put $x=\ln\cot(a/2)$, $y'=\ln\cot(b/2)$ and use polar coordinates $(\rho,\theta)$ for
$(\sinh[(x+y')/2],\sinh[(y'-x)/2])$. Then $t=1+\rho^2=\cosh x\cosh y'$ and
\begin{equation}
 \Z=8\int_0^{\pi/4}\dd\theta\int_1^\infty\frac{\ln t}{t}
 \ln\frac{t+\cot^2\theta}{t+\tan^2\theta}\,\dd t .
\end{equation}
At $z=\tan\theta$ the inner integral is $\Li_3(-z^2)-\Li_3(-z^{-2})=-\tfrac43\ln^3z-\tfrac{\pi^2}{3}\ln z$. Using $\int_0^1(-\ln z)^n\,\dd z/(1+z^2)=n!\,\beta(n+1)$ gives Eq.~\eqref{zmain}. In the $K_6$ projection the seven-source contributions to this integral cancel, leaving the coefficient $-234587373/8388608$ from six terms.

\subsection{Static input}
For comparison with the static expansion~\cite{Damour:2017ced,Foffa:2019hrb,Blumlein:2019zku,Brunello:2026anu}, at fixed harmonic separation $R$ write $V_{\rm stat}^{(G^7)}=-G^7\mathcal P_8(m_1,m_2)/R^7$ and $C_{ij}=[m_1^i m_2^j]\mathcal P_8$. The static result of Ref.~\cite{Brunello:2025gpf}, Eq.~(10), gives
\begin{equation}
 (C_{17},C_{26},C_{35},C_{44})=\left(\frac5{16},\frac{190}9,\frac{37651}{144},\frac{5852}9\right).
\end{equation}
The $3|5$ and $4|4$ sectors alone contribute $C_{35}$ and $C_{44}-2C_{35}$ to the quadratic and cubic mass coefficients, respectively. The full polynomial $\mathcal P_8/(m_1m_2M^6)$ gives $9C_{17}-4C_{26}+C_{35}$ and $d_4$, counting $4|4$ once. Restoring the proper-time couplings adds $10433/48$ and $1516/3$ to the auxiliary values $397/9$ and $1304/9$. We find
\begin{align}
 \mathcal B_3&=C_{35}+\frac{4639}{64}\pi^2-\frac{33972751}{35280}
 =\frac{4639}{64}\pi^2-\frac{1546766}{2205},\\
 d_4&=\mathcal P_8(1,-1)=C_{44}-2C_{35}+2C_{26}-2C_{17}=\frac{1520}{9}.
\end{align}
Subtracting $1644031/2205-4639\pi^2/64$ from $397/9$ gives $\mathcal B_3$. Let $h'$ count local hard factors. For $h'\ne1$, the endpoint density $(H_0+\epsilon H_1)r^{-1+(1-h')\epsilon}$ contributes $H_1/(1-h')$ at unit cutoff. The shifts $-23/126$ and $578/45$ are included in $397/9$. At $(1,-1)$ only $j=4$ survives in the basis $(m_1m_2)^j(m_1+m_2)^{8-2j}$.

\subsection{Limits}
For $X_A=m_A/M$, the free dispersion relation yields $P_0=[z^6](\sum_A X_A/\sqrt{1+X_A^2z})^{-13}/182$. Expanding the isotropic Schwarzschild action gives, with $j=7-i$,
\[
 P_i(0)=-\frac{(-1)^j}{2^i}\binom{1/2}{j}[z^i](1+z)^{6j-1}(1-z)^{1-2j},
 \qquad Q_i(0)=0.
\]
\subsection{Sensitivity of orbital checks}
\small
At each PN order $k=0,\ldots,6$ we use $D^0,\ldots,D^6$. Of these 49 moments, seven are Newtonian. For $k\ge1$, $D^0,\ldots,D^k$ give 27 equations in total, leaving 15 consistency checks. The 21 additional moments $D^7,D^8,D^9$ at the seven orders all agree. At 6PN they are insensitive to the four finite coefficients since $R_5,R_6,R_7$ are at most cubic. For example, $\delta\LL=\nu^2(6u^5w^2-13u^6w+7u^7)/7$ gives $\delta(J_r/J)=\nu^2\tau^6(15D^2/4+15D^3/8)$, leaving the circular energy and near-circular precession unchanged.

A different test probes a possible error common to the three projections. Adding $\nu^2u^6\dot r^2$ to the field Lagrangian gives $\delta\LL=\nu^2u^6(w-u)/6$ after averaging Eq.~\eqref{radialidentity} at $d=3$. The response $(R_6-R_7)/6$ at order $\nu^2$ shifts the $D^3$, $W_*$ and $D^2$ projections by $1/16$, $-1/2$ and $3/4$, respectively. All three would therefore give the same shift $\delta K_6=1/6$. The circular energy is unchanged, whereas $[x^6]\ke$ shifts by $\nu^2$.

\subsection{Scope of comparisons}
Through degree two in $L_r$ and $\ln(\ell/s)$, 269 of 336 entries vanish. The PN and PM comparison covers 52 nonzero constants and 12 nonzero logarithmic terms. In the basis $1,L_r,L_r^2$ it covers 165 of 168 entries, including structural zeros. The three remaining constants are given in Eqs.~\eqref{ca}--\eqref{cc}. Two implementations sharing lower-order fields agree internally on all 168 entries, including 101 zeros.
\end{document}